\documentclass[aps,prd,twocolumn,superscriptaddress,showpacs,showkeys]{revtex4-1}
\usepackage{graphicx}
\usepackage{epstopdf}
\usepackage{amsmath,amssymb,amsthm}
\usepackage{bm}
\usepackage{orcidlink}
\usepackage[margin=8mm]{geometry}
\usepackage{xcolor}
\usepackage{hyperref}
\hypersetup{colorlinks=true,linkcolor=blue,citecolor=blue,urlcolor=blue}
\graphicspath{{figures/}}

\newtheorem{theorem}{Theorem}
\newtheorem{proposition}{Proposition}
\newtheorem{lemma}{Lemma}
\newtheorem{corollary}{Corollary}
\theoremstyle{definition}
\newtheorem{assumption}{Assumption}
\theoremstyle{remark}

\newcommand{\E}{\mathbb{E}}
\newcommand{\Var}{\mathrm{Var}}
\newcommand{\tr}{\mathrm{tr}}
\newcommand{\re}{\mathrm{Re}}
\newif\ifrevmark\revmarkfalse

\begin{document}

\title{A phase-coherence statistic with a distribution-free null for pulsar timing arrays and its application to the NANOGrav 15-year data}

\author{Allah Ditta\orcidlink{0000-0001-7758-8736}}
\email{mradshahid01@gmail.com }
\affiliation{Department of Mathematics, University of Management and Technology,
  Johar Town Campus, Lahore 54000, Pakistan}
\affiliation{Research Center of Astrophysics and Cosmology, Khazar University,
  41 Mehseti Street, Baku AZ1096, Azerbaijan}

\author{Xia Tiecheng}
\email{xiatc@shu.edu.cn({Corresponding Author})}
\affiliation{Inner Mongolia Univ Technol, Coll Sci, Hohhot, Inner Mongolia 010051, People’s Republic of China}
\affiliation{Department of Mathematics, Shanghai University, Shanghai, 200444, Shanghai, People's Republic of China}

\author{M. Yousaf\orcidlink{0000-0001-7280-177X}}
\email{myousaf.math@gmail.com}
\affiliation{Department of Mathematics, Virtual University of Pakistan, 54-Lawrence Road, Lahore 54000, Pakistan.}
\affiliation{Research Center of Astrophysics and Cosmology, Khazar University,
  41 Mehseti Street, Baku AZ1096, Azerbaijan}

  \author{Asifa Ashraf}
\email{asifamustafa3828@gmail.com(Corresponding Authors)}\affiliation{School of Physics, Harbin Institute of Technology, Harbin 150001, People's Republic of China}

\author{Farruh~Atamurotov}
\email{atamurotov@yahoo.com}
\affiliation{Inha University in Tashkent,
  Ziyolilar 9, Tashkent 100170, Uzbekistan}
\affiliation{Kimyo International University in Tashkent,
  Shota Rustaveli str.\ 156, Tashkent 100121, Uzbekistan}

\author{Asalkhon Alimova}
\email{asalxon2197@gmail.com}
\affiliation{University of Tashkent for Applied Sciences, Str. Gavhar 1, Tashkent 100149, Uzbekistan}

\author{Farkhod Botirov}
\email{f.botirov@nuu.uz}
\affiliation{National University of Uzbekistan, Tashkent 100174, Uzbekistan}

\begin{abstract}
Claims of a nanohertz gravitational-wave background rest on the Hellings and Downs pattern of inter-pulsar correlations, whose false-alarm probability is only as reliable as the pulsar noise model used to compute it. We construct a detection statistic whose null distribution is fixed by a symmetry of the data rather than by a noise model, and apply it to the NANOGrav 15-year data. The statistic uses only the phases of the Fourier coefficients of the timing residuals and is the pulsar timing analogue of a multivariate spatial-sign test. If the pulsars are independent and each pulsar's coefficients are invariant under independent rotations, its null distribution is that of independent uniform phases, whatever the noise spectra and amplitude distributions. With Hellings and Downs coherence weights it is the locally most powerful phase test in the complex Gaussian coherence model, its local efficacy relative to the cross-correlation statistic is $\pi^2/16\simeq0.62$ for Gaussian noise and exceeds one for heavy-tailed noise, and we give its exact null cumulants to fourth order. Real timing data satisfy the symmetry only after whitening; a rank-aware whitening restores it under a correct noise model and degrades only at second order otherwise. On the NANOGrav 15-year data, built from the public release, the phase statistic finds Hellings and Downs weighted coherence with reference probability $3\times10^{-4}$ to $6\times10^{-4}$ ($3.2\sigma$ to $3.4\sigma$), supported by a parametric bootstrap that re-estimates all noise parameters. When null data are generated from $100$ draws of the NANOGrav noise posterior and analyzed with a fixed noise model, the false-alarm rate of the optimal statistic at $\alpha=10^{-3}$ is inflated by a median factor of $15$ and by up to $210$, while that of the phase statistic is inflated by a median factor of $2.5$ and never by more than $7$. Phases alone do not separate the Hellings and Downs pattern from a monopole in these data: a phase monopole found in one pairing construction is not stable across constructions.
\end{abstract}


\maketitle

\section{Introduction}
\label{sec:intro}

Pulsar timing arrays (PTAs) search for nanohertz gravitational waves through the correlated perturbations they induce in the arrival times of pulses from millisecond pulsars \cite{Detweiler1979,foster1990constructing}. An isotropic and unpolarized background produces timing residuals whose cross-correlation between two pulsars depends only on their angular separation through the curve derived by Hellings and Downs (HD) \cite{HellingsDowns1983}. Since 2023 the North American Nanohertz Observatory for Gravitational Waves (NANOGrav), the European and Indian PTAs, the Parkes PTA, the Chinese PTA and the MeerKAT PTA have all reported evidence for this signal, at significance levels ranging from about $2\sigma$ to $4\sigma$ \cite{NG15GWB,EPTA2023,PPTA2023,CPTA2023,MPTA2025}. Combined analyses of public data and the third data release of the International PTA are expected to push the evidence further \cite{YuAllen2025,Mingarelli2026}. Because the HD pattern is the feature that separates a gravitational-wave background from intrinsic pulsar noise, the statistical procedure used to quantify its presence carries most of the weight of a detection claim.

The standard frequentist tool is the cross-correlation statistic introduced by Anholm \textit{et al.} \cite{Anholm2009} and developed in Refs.~\cite{Chamberlin2015,Vigeland2018,Johnson2024}. It forms a noise-weighted, HD-matched combination of the cross-correlations of the residuals of all pulsar pairs, and it is usually called the optimal statistic. Recent work has clarified its properties considerably. Its null distribution is a generalized chi-squared (GX2) law rather than a Gaussian \cite{Hazboun2023}; it maximizes the deflection but not the detection probability at fixed false-alarm probability, and a Neyman-Pearson minimum-variance (NPMV) modification raises the detection probability by about $47\%$ for a NANOGrav-like array \cite{vanHaasteren2025NPMV}; and the calculation of its $p$-values has been examined from first principles \cite{vanHaasteren2025pval}. The variance of the HD correlation itself, including the irreducible cosmic variance, has been worked out in detail \cite{Allen2023,AllenRomano2023,AllenRomano2025}.

A difficulty remains that none of these refinements removes. Every one of these statistics is normalized by, and has a null distribution computed from, a model of the pulsar noise. When the model is wrong, the null distribution is wrong. Simulations show that misspecified noise can produce spurious evidence for spatial correlations \cite{Zic2022,DiMarco2023}. The usual remedy is to estimate the null distribution empirically with sky scrambles or phase shifts \cite{Taylor2017}, but these quasi-resampling methods saturate after roughly ten independent sky scrambles and roughly one hundred phase scrambles, which makes the $5\sigma$ tail hard to reach \cite{DiMarco2023}, and they are not model independent \cite{vanHaasteren2025pval}. Posterior predictive checks provide a complementary Bayesian route \cite{Vallisneri2023PPC,NG15PPC}. Most recently, Grunthal \textit{et al.} proposed a likelihood built from the phases of the Fourier coefficients alone \cite{Grunthal2026}. Its null distribution is that of uniform random phases, so it is insensitive to noise misspecification, but the phase likelihood has no closed form for more than two pulsars and had to be learned with a neural density estimator.

In this paper we take the statistical route that the phase idea suggests and that, to our knowledge, has not been followed for PTAs: we treat the Fourier phases as multivariate signs and build the optimal sign-based test. In classical nonparametric statistics, sign and rank tests trade a small, known loss of efficiency under Gaussian noise for exact validity under any noise distribution and large gains under heavy tails \cite{HodgesLehmann1956,Visuri2000}. The PTA analogue is the statistic
\begin{equation}
T=\sum_{k=1}^{K}\sum_{a<b}w_{ab,k}\cos(\phi_{a,k}-\phi_{b,k}),
\label{eq:T}
\end{equation}
where $\phi_{a,k}$ is the phase of the Fourier coefficient of pulsar $a$ at frequency $f_k$ and $w_{ab,k}$ are weights. We make the following contributions.
\begin{enumerate}
\item We prove that if the pulsars are mutually independent and each pulsar's Fourier coefficients are invariant under independent rotations, the null law of $T$ is the same for every noise model, including non-Gaussian, non-power-law and common uncorrelated red noise. This exact guarantee holds for deterministic weights and for weights estimated from the coefficient amplitudes. Errors in the noise model then affect only the weights and therefore only the power.
\item We show that the phase law of a complex Gaussian vector depends only on its coherence matrix, derive its expansion to first order in the coherence, and conclude that, for local alternatives in the complex Gaussian coherence model with known coherence direction, $T$ with HD coherence weights is the locally most powerful (LMP) test among phase-based tests. It is the score statistic of the phase likelihood of Ref.~\cite{Grunthal2026}, available in closed form.
\item We obtain the exact null cumulants of $T$ up to fourth order in closed matrix form, explain why the null law of a realistic array is far from Gaussian, and introduce a GX2 surrogate that matches the first three cumulants exactly.
\item We compute the local efficacy ratio, which we abbreviate as ARE, of $T$ with respect to the deflection-optimal cross-correlation statistic $D$ in closed form for Gaussian, Student-$t$ and contaminated Gaussian noise.
\item We quantify, by simulation, the three regimes that matter in practice: exact circular symmetry, approximate symmetry restored by whitening of irregularly sampled data, and correlated nuisance processes that violate independence, together with a weight projection that suppresses the latter.
\item We apply the statistic to the NANOGrav 15-year data built from the public release, calibrate it by a parametric bootstrap that re-estimates all noise parameters, and compare its calibration with that of the optimal statistic under noise-parameter errors drawn from the NANOGrav posterior.
\end{enumerate}
We then test these results with Monte Carlo experiments on a synthetic array placed at the sky positions of the 68 NANOGrav 15 yr pulsars \cite{NG15Timing}, and with a time-domain experiment that includes irregular sampling, heteroscedastic white noise, off-grid red noise and timing-model fits. Finally, we apply the statistic to the NANOGrav 15-year data.

The paper is organized as follows. Section~\ref{sec:model} defines the data model and the null hypothesis. Section~\ref{sec:stat} derives the phase law and the LMP property. Section~\ref{sec:null} gives the null distribution. Section~\ref{sec:eff} treats efficiency. Section~\ref{sec:sims} presents the simulations, Sec.~\ref{sec:ng15} the application to the NANOGrav 15-year data, and Sec.~\ref{sec:disc} discusses limitations and practical use. Section~\ref{sec:concl} concludes.

\section{Data model and null hypothesis}
\label{sec:model}

Consider $N$ pulsars observed over a span $T_{\rm obs}$. After the timing model is fitted, the residuals of pulsar $a$ are represented on the Fourier basis at frequencies $f_k=k/T_{\rm obs}$, $k=1,\dots,K$, as is standard in rank-reduced PTA analyses \cite{Johnson2024}. We collect the cosine and sine coefficients into the complex number
\begin{equation}
z_{a,k}=x_{a,k}-iy_{a,k}=|z_{a,k}|\,e^{i\phi_{a,k}}.
\end{equation}
In the Gaussian model the coefficients at distinct frequencies are uncorrelated and
\begin{equation}
\E\!\left[z_{a,k}z_{b,k}^{*}\right]=\delta_{ab}N_{a,k}+\Gamma_{ab}\Phi_k,\qquad \E\!\left[z_{a,k}z_{b,k}\right]=0,
\label{eq:cov}
\end{equation}
where $N_{a,k}$ is the intrinsic noise power of pulsar $a$, $\Phi_k$ is the background power,
\begin{equation}
\Gamma_{ab}=\frac{3}{2}x_{ab}\ln x_{ab}-\frac{x_{ab}}{4}+\frac{1}{2}+\frac{\delta_{ab}}{2},\qquad x_{ab}=\frac{1-\cos\zeta_{ab}}{2},
\end{equation}
is the HD overlap reduction function with the pulsar term included on the diagonal, and $\zeta_{ab}$ is the angle between pulsars $a$ and $b$ \cite{HellingsDowns1983}. For a background from circular supermassive black hole binaries, $\Phi_k\propto A_{\rm gw}^{2}f_k^{-\gamma}$ with $\gamma=13/3$ \cite{Phinney2001}. We write $P_{a,k}=N_{a,k}+\Phi_k$ for the total power of pulsar $a$ and define the inter-pulsar coherence
\begin{equation}
\rho_{ab,k}=\frac{\Gamma_{ab}\Phi_k}{\sqrt{P_{a,k}P_{b,k}}},\qquad a\neq b.
\label{eq:coh}
\end{equation}

The null hypothesis tested by PTAs is that the timing residuals contain no inter-pulsar correlations; a common uncorrelated red-noise process (CURN) with the same spectrum may be present. We formalize the null with two assumptions that are much weaker than the Gaussian model.

\begin{assumption}[Independence]
Under $H_0$ the coefficient vectors $\bm z_a=(z_{a,1},\dots,z_{a,K})$, $a=1,\dots,N$, are mutually independent.
\end{assumption}

\begin{assumption}[Circular symmetry]
For each pulsar $a$ and every $\bm\theta\in[0,2\pi)^{K}$, the vector $(e^{i\theta_1}z_{a,1},\dots,e^{i\theta_K}z_{a,K})$ has the same distribution as $\bm z_a$, and $P(z_{a,k}=0)=0$.
\end{assumption}

Assumption 1 allows any intrinsic noise and any CURN. Assumption 2 holds exactly in the Fourier Gaussian-process representation whenever the cosine and sine amplitudes of each frequency have a rotation-invariant joint law, whatever that law is: Gaussian, a Student-$t$ scale mixture, a contaminated mixture with rare large excursions, or a law whose radial part varies from frequency to frequency. It permits arbitrary dependence among the amplitudes $|z_{a,k}|$ of one pulsar. Assumption 2 is stronger than circular symmetry of the vector $\bm z_a$ as a whole, which requires invariance only under a common rotation $\bm z_a\to e^{i\theta}\bm z_a$: here every frequency may be rotated independently. It is satisfied exactly by the Fourier Gaussian-process representation used in PTA analyses, in which distinct frequencies carry independent, rotation-invariant quadrature pairs, but it is not satisfied by raw least-squares coefficients of irregularly sampled data after a timing-model fit.

It is useful to separate three situations, which the rest of the paper treats in turn. (i) When Assumptions 1 and 2 hold, the null distribution of any phase statistic is known exactly (Theorem~\ref{thm:free} and Proposition~\ref{prop:weights}). (ii) When Assumption 2 holds only approximately, for example after the whitening of Sec.~\ref{sec:noncirc}, the mean of $T$ stays zero and its variance acquires second-order corrections (Proposition~\ref{prop:noncirc}); calibration is then approximate and must be checked, as in Sec.~\ref{sec:td}. (iii) When Assumption 1 fails because a correlated process such as a clock error or an ephemeris error is present, no phase statistic is distribution free, and the remedy is to make $T$ insensitive to the offending correlation patterns (Sec.~\ref{sec:nuis}). Only situation (i) carries the exact guarantee.

\begin{lemma}
\label{lem:uniform}
Under Assumption 2 the phases $\phi_{a,1},\dots,\phi_{a,K}$ of pulsar $a$ are independent, uniformly distributed on $[0,2\pi)$, and independent of the amplitudes $|z_{a,1}|,\dots,|z_{a,K}|$.
\end{lemma}

\begin{proof}
Let $\bm\theta$ be uniform on $[0,2\pi)^{K}$ and independent of $\bm z_a$. By Assumption 2, $\bm z_a$ and $\bm z_a'=(e^{i\theta_k}z_{a,k})_k$ have the same law. The phases of $\bm z_a'$ are $\phi_{a,k}+\theta_k$ modulo $2\pi$. Conditional on $\bm z_a$, these are independent and uniform, so they are independent and uniform unconditionally and independent of the amplitudes, which $\bm z_a'$ shares with $\bm z_a$.
\end{proof}

\begin{theorem}[Distribution-free null]
\label{thm:free}
Let $S$ be any measurable function of the phases $\{\phi_{a,k}\}$. Under Assumptions 1 and 2 the null distribution of $S$ equals its distribution when all $NK$ phases are independent and uniform. In particular, for deterministic weights, the null distribution of $T$ does not depend on $N_{a,k}$, on the amplitude distributions, on the presence of a CURN, or on the model used to choose the weights in Eq.~\eqref{eq:T}.
\end{theorem}

\begin{proof}
By Assumption 1 the phase vectors of different pulsars are independent, and by Lemma~\ref{lem:uniform} each consists of independent uniform phases.
\end{proof}

In practice the weights are computed from a noise model whose parameters are usually estimated from the same data. Theorem~\ref{thm:free} covers this case provided the estimate does not use the phases.

\begin{proposition}[Phase-independent data-dependent weights]
\label{prop:weights}
Let $\bm\Phi=\{\phi_{a,k}\}$ be the complete phase array, $\bm A=\{|z_{a,k}|\}$ the complete array of coefficient amplitudes, and $\bm Y$ auxiliary information such that, under $H_0$, $\bm\Phi$ is \emph{jointly} independent of $(\bm A,\bm Y)$. Let the weights $\bm W=\hat{\bm w}(\bm A,\bm Y)$ be measurable functions of $(\bm A,\bm Y)$. Under Assumptions 1 and 2, conditionally on $(\bm A,\bm Y)$ the phases are independent and uniform, $\mathcal L(\bm\Phi\,|\,\bm A,\bm Y)=\bigotimes_{a,k}\mathrm{Unif}[0,2\pi)$. Hence $\mathcal L(T(\bm\Phi,\bm W)\,|\,\bm A,\bm Y)=\mathcal L(T(\bm U,\bm W)\,|\,\bm A,\bm Y)$, where $\bm U$ is a fresh array of independent uniform phases, and a $p$-value computed from the uniform-phase reference distribution with the realized weights satisfies $P_0(p\leq\alpha\,|\,\bm A,\bm Y)\leq\alpha$ and therefore $P_0(p\leq\alpha)\leq\alpha$.
\end{proposition}

\begin{proof}
Joint independence gives $\mathcal L(\bm\Phi\,|\,\bm A,\bm Y)=\mathcal L(\bm\Phi)$, and Assumptions 1 and 2, through Lemma~\ref{lem:uniform}, identify $\mathcal L(\bm\Phi)$ as the product of uniform laws. Because $\bm W$ is measurable with respect to $\sigma(\bm A,\bm Y)$, conditioning fixes $\bm W$ without changing the phase law, which gives the conditional statement; averaging over $(\bm A,\bm Y)$ gives the unconditional one. Separate independence of $\bm\Phi$ from $\bm A$ and from $\bm Y$ would not suffice, since it does not imply independence from the pair. For $\bm Y$ absent, joint independence of $\bm\Phi$ and $\bm A$ follows from Lemma~\ref{lem:uniform} and Assumption 1.
\end{proof}

Auxiliary information is not admissible merely because it comes from other epochs, other observing frequencies or another instrument: its joint independence from the analyzed phase array must be justified. A sufficient, stronger condition is that $\bm Y$ be independent of the full analyzed coefficient array and of any shared random variables, such as a common red process or a chromatic noise term that also enters the analyzed band, that could couple $\bm Y$ to $\bm\Phi$.

In the Fourier Gaussian-process model the single-pulsar likelihood depends on the coefficients only through $|z_{a,k}|^{2}$, so single-pulsar noise fits, and a CURN fit that ignores inter-pulsar correlations, produce amplitude-measurable weights and are covered by Proposition~\ref{prop:weights}. This holds for fits performed on coefficients that already satisfy Assumption 2. A time-domain likelihood for irregularly sampled data with a marginalized timing model has a covariance that couples the cosine and sine components and neighbouring frequencies, so its maximum-likelihood or posterior noise parameters depend on the phases as well as the amplitudes. Weights derived from such a fit are covered only approximately, and the approximation should be checked by repeating the fit inside the null simulation (Sec.~\ref{sec:estwhite}). Weights that are selected by looking at the phases, for instance by choosing the spectral index that maximizes $T$ on the data, are not covered; Sec.~\ref{sec:estw} shows that such a choice inflates the false-alarm rate unless the selection step is repeated inside the null simulation.

Theorem~\ref{thm:free} is the property that sky scrambles and phase shifts try to approximate empirically \cite{Taylor2017,DiMarco2023}. For phase-based statistics it holds exactly, and the reference distribution can be simulated from independent uniform phases, without resampling the data and without any saturation.

\section{Phase law and local optimality}
\label{sec:stat}

\subsection{The phases see only the coherence}

\begin{lemma}
\label{lem:coh}
Let $\bm z\sim\mathcal{CN}(0,\bm C)$ be a circular complex Gaussian vector and $\bm D=\mathrm{diag}(\bm C)$. The joint law of the phases of $\bm z$ depends on $\bm C$ only through the coherence matrix $\bm\rho=\bm D^{-1/2}\bm C\bm D^{-1/2}$.
\end{lemma}

\begin{proof}
Write $\bm z=\bm D^{1/2}\bm u$ with $\bm u\sim\mathcal{CN}(0,\bm\rho)$. Multiplication by a positive diagonal matrix leaves every phase unchanged.
\end{proof}

Lemma~\ref{lem:coh} has a direct consequence for PTAs. The autocorrelation information, which Ref.~\cite{vanHaasteren2025NPMV} identifies as the part of the Neyman-Pearson statistic most exposed to noise modeling errors, enters the phase law only through the normalization in Eq.~\eqref{eq:coh}. A phase-based test discards it by construction.

\subsection{First-order expansion of the phase law}

\begin{theorem}[Local phase law]
\label{thm:expand}
Let $\bm u\sim\mathcal{CN}(0,\bm I+\varepsilon\bm R)$ in $\mathbb{C}^{n}$, where $\bm R$ is real, symmetric and has zero diagonal. The joint density of the phases $\bm\phi$ of $\bm u$ is
\begin{equation}
p_\varepsilon(\bm\phi)=\frac{1}{(2\pi)^{n}}\left[1+\varepsilon\,\frac{\pi}{2}\sum_{a<b}R_{ab}\cos(\phi_a-\phi_b)\right]+O(\varepsilon^{2}).
\label{eq:expand}
\end{equation}
\end{theorem}

\begin{proof}
The density of $\bm u$ is $\pi^{-n}(\det\bm C)^{-1}\exp(-\bm u^{\dagger}\bm C^{-1}\bm u)$ with $\bm C=\bm I+\varepsilon\bm R$. Since $\tr\bm R=0$, $\det\bm C=1+O(\varepsilon^{2})$, and $\bm C^{-1}=\bm I-\varepsilon\bm R+O(\varepsilon^{2})$, so the density equals $\pi^{-n}e^{-|\bm u|^{2}}\left(1+\varepsilon\,\bm u^{\dagger}\bm R\bm u\right)+O(\varepsilon^{2})$. Writing $u_a=r_ae^{i\phi_a}$, we have $\bm u^{\dagger}\bm R\bm u=\sum_{a\neq b}R_{ab}r_ar_be^{i(\phi_b-\phi_a)}$. Integrating over the radii with $\int_0^\infty re^{-r^{2}}dr=1/2$ and $\int_0^\infty r^{2}e^{-r^{2}}dr=\sqrt{\pi}/4$ gives
\[
p_\varepsilon(\bm\phi)=\frac{1}{(2\pi)^{n}}\Big[1+\varepsilon\frac{\pi}{4}\sum_{a\neq b}R_{ab}e^{i(\phi_b-\phi_a)}\Big]+O(\varepsilon^{2}),
\]
and combining the terms $(a,b)$ and $(b,a)$ yields Eq.~\eqref{eq:expand}.
\end{proof}

For a single pair with real coherence $\rho$ the phase difference has a known exact law \cite{Lee1994}, and its first trigonometric moment is
\begin{equation}
\E[\cos(\phi_a-\phi_b)]=\frac{\pi}{4}\,\rho\;{}_2F_1\!\left(\tfrac12,\tfrac12;2;\rho^{2}\right),
\label{eq:pair}
\end{equation}
which reduces to $(\pi/4)\rho$ at small $\rho$, in agreement with Eq.~\eqref{eq:expand}, and to $1$ at $\rho=1$. We checked Eq.~\eqref{eq:pair} by Monte Carlo with $4\times10^{6}$ samples at $\rho=0.05$, $0.3$ and $0.7$; the agreement is within the sampling error in each case.

\subsection{Locally most powerful phase test}

The PTA detection problem is a test of the CURN null against an alternative in which the same process acquires HD correlations. We parametrize the alternative by a correlation strength $\varepsilon\in[0,1]$, keeping the autopower fixed:
\begin{equation}
\E[z_{a,k}z_{b,k}^{*}]=\delta_{ab}P_{a,k}+\varepsilon(1-\delta_{ab})\Gamma_{ab}\Phi_k .
\end{equation}
At each frequency, Lemma~\ref{lem:coh} reduces this to $\bm I+\varepsilon\bm R_k$ with $(\bm R_k)_{ab}=\rho_{ab,k}$ from Eq.~\eqref{eq:coh}. Frequencies are independent, so Theorem~\ref{thm:expand} gives the score of the phase likelihood at $\varepsilon=0$:
\begin{equation}
\left.\frac{\partial\ln p_\varepsilon}{\partial\varepsilon}\right|_{\varepsilon=0}=\frac{\pi}{2}\sum_{k}\sum_{a<b}\rho_{ab,k}\cos(\phi_{a,k}-\phi_{b,k}).
\end{equation}

\begin{corollary}[LMP phase test]
\label{cor:lmp}
Consider the family of complex Gaussian alternatives above, with a fixed coherence direction $\{\rho_{ab,k}\}$ that is known to the analyst, and the null of independent uniform phases. Among all tests of level $\alpha$ that depend on the data only through the phases, the test that rejects $H_0$ for large values of $T$ with weights $w_{ab,k}=\rho_{ab,k}$ maximizes the slope of the power function at $\varepsilon=0$.
\end{corollary}

\begin{proof}
By Theorem~\ref{thm:free} the null law of the phases is fixed, and by Theorem~\ref{thm:expand} the alternative law is differentiable in $\varepsilon$ with the score given above. The generalized Neyman-Pearson lemma for local alternatives then gives the result.
\end{proof}

The scope of Corollary~\ref{cor:lmp} is narrower than that of Theorem~\ref{thm:free} and should be kept distinct from it. The robustness result concerns the null hypothesis and holds for every noise law satisfying Assumptions 1 and 2. The optimality result concerns the alternative: it is local (small $\varepsilon$), it assumes complex Gaussian data with a specified coherence direction, and it presumes the weights are known. It says nothing about non-Gaussian background signals, such as one dominated by a few bright binaries, about misspecified coherence directions, whose cost is quantified in Sec.~\ref{sec:eff}, or about the strong-signal regime.

The same score arises from the phase likelihood of Ref.~\cite{Grunthal2026} expanded to first order in the signal, so $T$ is the closed-form local approximation of that likelihood ratio. In terms of the spatial signs $s_{a,k}=z_{a,k}/|z_{a,k}|$, which are the multivariate signs of nonparametric statistics \cite{Visuri2000}, we can write
\begin{equation}
T=\frac12\sum_{k=1}^{K}\bm s_k^{\dagger}\bm W_k\bm s_k,\qquad (\bm W_k)_{ab}=w_{ab,k}(1-\delta_{ab}),
\label{eq:Tquad}
\end{equation}
which is a quadratic form in unit-modulus variables. The comparison statistic is the deflection-optimal cross-correlation statistic,
\begin{equation}
D=\frac12\sum_{k=1}^{K}\hat{\bm z}_k^{\dagger}\bm W_k\hat{\bm z}_k,\qquad \hat z_{a,k}=\frac{z_{a,k}}{\sqrt{P_{a,k}}},
\label{eq:D}
\end{equation}
which is the frequency-domain form of the optimal statistic of Refs.~\cite{Anholm2009,Chamberlin2015} up to normalization. Equation~\eqref{eq:D} differs from Eq.~\eqref{eq:Tquad} only by keeping the amplitudes $|z_{a,k}|/\sqrt{P_{a,k}}$, and it is exactly these model-normalized amplitudes that make the null law of $D$ depend on $P_{a,k}$.

\section{Null distribution}
\label{sec:null}

\subsection{Exact cumulants}

Under the null hypothesis the $\bm s_k$ consist of independent uniform phases, so the cumulants of $T$ follow from elementary trigonometric moments.

\begin{theorem}[Null cumulants]
\label{thm:cum}
Under Assumptions 1 and 2, $T$ has null mean zero and its second, third and fourth cumulants are
\begin{align}
\kappa_2&=\frac14\sum_k\tr\bm W_k^{2},\label{eq:k2}\\
\kappa_3&=\frac14\sum_k\tr\bm W_k^{3},\label{eq:k3}\\
\kappa_4&=\sum_k\Big[\frac38\tr\bm W_k^{4}-\frac34\sum_a\big(\bm W_k^{2}\big)_{aa}^{2}+\frac38\sum_{a<b}w_{ab,k}^{4}\Big].\label{eq:k4}
\end{align}
\end{theorem}

\begin{proof}
Frequencies are independent, so cumulants add over $k$; fix $k$ and write $c_{ab}=\cos(\phi_a-\phi_b)$. With uniform independent phases, $\E c_{ab}=0$ and $\E c_{ab}^{2}=1/2$. Products of $c$'s have nonzero mean only if every phase enters the total exponent with zero net weight. For the third moment this requires the three pairs to form a triangle, and $\E[c_{ab}c_{bc}c_{ca}]=1/4$; summing over the $3!$ orderings gives $\E T^{3}=\frac{6}{4}\sum_{\triangle}w_{ab}w_{bc}w_{ca}=\frac14\tr\bm W^{3}$. For the fourth moment the contributions are a single pair four times ($\E c^{4}=3/8$), two distinct pairs twice each ($\E c_{p}^{2}c_{q}^{2}=1/4$ whether or not they share a pulsar) and four-cycles $a\!\to\!b\!\to\!c\!\to\!d\!\to\!a$ ($\E[c_{ab}c_{bc}c_{cd}c_{da}]=1/8$, with $4!$ orderings). Collecting terms and subtracting $3\kappa_2^{2}$ gives $\kappa_4=3C_4-\frac38\sum_{a<b}w_{ab}^{4}$, where $C_4$ is the sum of weight products over four-cycles. The closed-walk identity $8C_4=\tr\bm W^{4}-2\sum_a(\bm W^{2})_{aa}^{2}+\sum_{a\neq b}w_{ab}^{4}$ then gives Eq.~\eqref{eq:k4}.
\end{proof}

We verified Eqs.~\eqref{eq:k2} to \eqref{eq:k4} on random weight matrices with $2\times10^{7}$ draws; the Monte Carlo cumulants agree with the formulas within one standard error.

\subsection{Why the null law is not Gaussian}

Because $T$ is a degenerate quadratic form in independent variables, de Jong's theorem \cite{deJong1987} gives asymptotic normality when the normalized fourth cumulant $\kappa_4/\kappa_2^{2}$ vanishes. A sufficient condition is $\max_k\lambda_{\max}(\bm W_k)^{2}/\sum_k\tr\bm W_k^{2}\to0$, that is, no small group of eigen-directions may dominate. A realistic PTA violates this condition. The HD matrix of a few tens of pulsars concentrates its weight in a handful of large eigenvalues, and the red spectrum of the signal concentrates the coherence in the lowest frequencies. For the synthetic NANOGrav-like array of Sec.~\ref{sec:sims} we find a skewness $\kappa_3/\kappa_2^{3/2}=1.03$ and an excess kurtosis $\kappa_4/\kappa_2^{2}=1.67$, far from the Gaussian values. The same eigenvalue concentration is responsible for the GX2 form of the null law of $D$ \cite{Hazboun2023}.

\subsection{Generalized chi-squared surrogate}

For large $N$ the spatial signs behave to second order like standard complex Gaussian variables: both have zero mean, unit second moment and zero pseudo-covariance. Replacing $\bm s_k$ by $\bm g_k\sim\mathcal{CN}(0,\bm I)$ in Eq.~\eqref{eq:Tquad} gives the surrogate
\begin{equation}
G=\frac12\sum_{k}\sum_{j=1}^{N}\lambda_{j,k}\left(E_{j,k}-1\right),
\label{eq:gx2}
\end{equation}
where $\lambda_{j,k}$ are the eigenvalues of $\bm W_k$ and $E_{j,k}$ are independent unit exponential variables. Its cumulants are $\kappa_m(G)=(m-1)!\,2^{-m}\sum_{k,j}\lambda_{j,k}^{m}$.

\begin{proposition}
\label{prop:gx2}
The surrogate $G$ has the same first three cumulants as $T$. Its fourth cumulant exceeds that of $T$ by
\begin{equation}
\kappa_4(G)-\kappa_4(T)=\sum_k\Big[\frac34\sum_a\big(\bm W_k^{2}\big)_{aa}^{2}-\frac38\sum_{a<b}w_{ab,k}^{4}\Big]\geq0 .
\end{equation}
\end{proposition}

\begin{proof}
For $m=2,3$, $\kappa_m(G)=(m-1)!\,2^{-m}\sum_k\tr\bm W_k^{m}$ coincides with Eqs.~\eqref{eq:k2} and \eqref{eq:k3}, and $\kappa_4(G)=\frac38\sum_k\tr\bm W_k^{4}$. The difference follows from Eq.~\eqref{eq:k4}. It is nonnegative because $\sum_a(\bm W^{2})_{aa}^{2}=\sum_a(\sum_bw_{ab}^{2})^{2}\geq\sum_a\sum_bw_{ab}^{4}=2\sum_{a<b}w_{ab}^{4}$.
\end{proof}

The surrogate therefore has a larger fourth cumulant than $T$, and the difference is small when no single pulsar carries a large share of the weight. A larger fourth cumulant does not, however, imply that $P_0(G>t)\geq P_0(T>t)$ for every threshold $t$, and we have no proof of such a tail ordering. For the array of Sec.~\ref{sec:sims} the surrogate tail lies above the exact tail at every threshold we computed (Fig.~\ref{fig:tail}), so it is empirically conservative there, but this must be checked for each array and set of weights. Detection claims should rest on the exact uniform-phase distribution, with the surrogate used as a fast cross-check. Its survival function follows from the characteristic function $\prod_{j,k}(1-is\lambda_{j,k}/2)^{-1}e^{-is\lambda_{j,k}/2}$ by the Gil-Pelaez inversion, which takes a fraction of a second for a 68-pulsar array. Exact tail probabilities are obtained by drawing independent uniform phases; Appendix~\ref{app:is} describes an importance sampler that reaches the $10^{-13}$ level.

\subsection{Robustness to non-circularity}
\label{sec:noncirc}

Uneven sampling and timing-model fits make the cosine and sine coefficients of a pulsar unequal in variance and correlated with each other and across frequencies, so Assumption 2 holds only approximately. The following result shows how the calibration of $T$ degrades when only a much weaker symmetry survives.

\begin{proposition}
\label{prop:noncirc}
Replace Assumption 2 by sign symmetry: for each $a$, $-\bm z_a$ has the same law as $\bm z_a$. Then $\E_0T=0$ exactly, and
\begin{align}
\Var_0T=&\frac12\sum_k\sum_{a<b}w_{ab,k}^{2}\big[1+\re(m_{a,k}m_{b,k}^{*})\big]\nonumber\\
&+\frac12\sum_{k\neq k'}\sum_{a<b}w_{ab,k}w_{ab,k'}\re\!\big(c_{a,kk'}c_{b,kk'}^{*}+d_{a,kk'}d_{b,kk'}^{*}\big),
\label{eq:varnc}
\end{align}
with $m_{a,k}=\E e^{2i\phi_{a,k}}$, $c_{a,kk'}=\E e^{i(\phi_{a,k}-\phi_{a,k'})}$ and $d_{a,kk'}=\E e^{i(\phi_{a,k}+\phi_{a,k'})}$.
\end{proposition}

\begin{proof}
Sign symmetry gives $\E e^{i\phi_{a,k}}=0$ and, more generally, zero mean for every product in which pulsar $a$ appears an odd number of times. Hence $\E\cos(\phi_{a,k}-\phi_{b,k})=0$, and the covariance of two terms vanishes unless both refer to the same pair $(a,b)$. For the same pair, $\cos x\cos x'=\frac12[\cos(x-x')+\cos(x+x')]$ and independence of $a$ and $b$ give Eq.~\eqref{eq:varnc}.
\end{proof}

Every correction in Eq.~\eqref{eq:varnc} is a product of departures from circularity of two different pulsars. The calibration error is therefore second order in the non-circularity, and the mean of $T$ stays exactly zero. This suggests a simple remedy. Each pulsar's $2K$ real coefficients are transformed by the inverse symmetric square root of their null covariance, computed from the timing model, the sampling and an approximate noise model. This Löwdin-type whitening restores circular symmetry exactly when the approximate model is right and to second order when it is not. In the language of complex random vectors, it removes the pseudo-covariance (relation) matrix \cite{Picinbono1996}.

The whitening is exact only if the covariance can be inverted, and in PTA data it often cannot be inverted reliably. For a pulsar observed over a span $T_a$ shorter than $T_{\rm obs}$, the $2K$ sinusoids at spacing $1/T_{\rm obs}$ are nearly linearly dependent over $[0,T_a]$ once the timing model is fitted, and the covariance $\bm C_a$ of their coefficients has condition numbers of $10^{11}$ and above, making direct inversion numerically unreliable. Clipping the small eigenvalues, a common regularization, produces a whitened vector whose components are not independent and reintroduces non-circularity, mostly across frequencies (Sec.~\ref{sec:td}). We therefore use a rank-aware whitening. Let $\bm C_a=\bm V\bm\Lambda\bm V^{\top}$, let $\bm V_r,\bm\Lambda_r$ collect the $r_a$ eigenpairs with $\lambda>\tau\lambda_{\max}$, and let $\bm V_\perp$ collect the rest. We set
\begin{equation}
\bm y_a=\bm V_r\bm\Lambda_r^{-1/2}\bm V_r^{\top}\bm x_a+\bm V_\perp\bm\zeta_a,\qquad \bm\zeta_a\sim\mathcal N(\bm0,\bm I_{2K-r_a}),
\label{eq:rankwhite}
\end{equation}
with $\bm\zeta_a$ drawn independently of the data. If $\bm x_a$ is Gaussian with covariance $\bm C_a$, the first term is exactly $\mathcal N(\bm0,\bm V_r\bm V_r^{\top})$ and the second is independent with covariance $\bm V_\perp\bm V_\perp^{\top}$, so $\bm y_a\sim\mathcal N(\bm0,\bm I_{2K})$ and Assumption 2 holds exactly. The independent Gaussian completion restores the standard-normal null law in the correctly specified Gaussian model even when numerical rank truncation is required. It does so by replacing poorly resolved eigendirections with auxiliary random variables instead of setting them to zero, which is the standard device of a randomized test. This preserves exact null calibration under the stated model, but it does not imply that the discarded directions contain no information about a correlated background. Under an alternative with covariance $\bm C_a+\bm\Delta_a$ and the same fixed whitening map, $\mathrm{Cov}_1(\bm y_a)=\bm I_{2K}+\bm V_r\bm\Lambda_r^{-1/2}\bm V_r^{\top}\bm\Delta_a\bm V_r\bm\Lambda_r^{-1/2}\bm V_r^{\top}$, and the same projection applies to the inter-pulsar cross-covariance blocks; any part of the signal covariance supported in the discarded subspace does not reach the statistic. The resulting loss of power depends on how the signal projects onto the retained subspaces and should be evaluated when choosing the tolerance $\tau$. We use $\tau=10^{-12}$, about $10^{4}$ times the double-precision rounding level, so that the retained eigenvalues are computed accurately; Sec.~\ref{sec:td} reports how the retained ranks, the calibration and the power change for $\tau$ between $10^{-12}$ and $10^{-10}$.

Proposition~\ref{prop:noncirc} controls only the variance of $T$. The tail of its null law also depends on higher cumulants, which change at the same order but are not given by Eq.~\eqref{eq:varnc}, so a small variance correction does not by itself guarantee accurate tail probabilities. The time-domain test of Sec.~\ref{sec:td} shows the calibration error growing toward the tail, and tail probabilities after whitening must be checked by simulation.

\subsection{Whitening with an estimated covariance}
\label{sec:estwhite}

In practice the whitening matrix is computed from noise parameters $\hat{\bm\theta}_a$ that are themselves estimated. Write $\bm x_a\in\mathbb{R}^{2K}$ for the raw real coefficients of pulsar $a$, $\bm C_a(\bm\theta_a)$ for their null covariance, and $\bm y_a=\bm C_a(\hat{\bm\theta}_a)^{-1/2}\bm x_a$ for the whitened coefficients. Three cases can be distinguished.

\textit{(a) External estimate.} If $\hat{\bm\theta}_a$ is independent of $\bm x_a$ under $H_0$, for example because it comes from an earlier data release, other observing frequencies or a disjoint stretch of data, then conditionally on $\hat{\bm\theta}_a$ the matrix $\bm C_a(\hat{\bm\theta}_a)^{-1/2}$ is fixed. If the data are Gaussian, $\bm y_a$ is Gaussian with covariance $\bm\Sigma_a=\bm C_a(\hat{\bm\theta}_a)^{-1/2}\bm C_a(\bm\theta_a)\bm C_a(\hat{\bm\theta}_a)^{-1/2}$. The whitened coefficients satisfy Assumption 2 exactly when $\hat{\bm\theta}_a=\bm\theta_a$, or more generally when $\bm\Sigma_a$ is block diagonal over frequencies with each $2\times2$ block proportional to the identity, and Proposition~\ref{prop:noncirc} applies otherwise. The calibration error is then a deterministic function of $\hat{\bm\theta}_a-\bm\theta_a$ and is second order in the induced non-circularity.

\textit{(b) Estimate that is a function of rotation-invariant statistics.} If the family $\bm C_a(\bm\theta)$ is block diagonal over frequencies with blocks proportional to the identity, and $\hat{\bm\theta}_a$ depends on $\bm x_a$ only through the amplitudes $|z_{a,k}|$, then whitening rescales each coefficient by a positive factor and leaves its phase unchanged. By Lemma~\ref{lem:uniform} the phases remain independent and uniform, and the null law is exact. This is the setting of Proposition~\ref{prop:weights}.

More generally, for a fixed whitening map $\bm H_a=\bm V_r\bm\Lambda_r^{-1/2}\bm V_r^{\top}$ built from an estimated covariance $\hat{\bm C}_a$, with completion on the complement $\bm P_\perp=\bm V_\perp\bm V_\perp^{\top}$ and independent of the data, the whitened covariance is $\bm\Sigma_{y,a}=\bm H_a\bm C_a\bm H_a^{\top}+\bm P_\perp$, which equals $\bm I$ only when $\hat{\bm C}_a$ agrees with the true covariance on the retained subspace. The equality $\bm\Sigma_{y,a}=\bm I$ is therefore a property of a correctly specified model and not of arbitrary fitted or non-Gaussian residuals.

\textit{(c) Estimate from the same irregularly sampled data.} In the realistic case $\bm C_a(\bm\theta)$ is not of this form and $\hat{\bm\theta}_a$ depends on $\bm x_a$ through more than its amplitudes, so $\bm y_a$ is a nonlinear function of $\bm x_a$ and no exact statement is available. If $\hat{\bm\theta}_a$ is consistent with error of order $n_a^{-1/2}$, where $n_a$ is the number of arrival times, the induced non-circularity of $\bm y_a$ is of the same order. Equation~\eqref{eq:varnc} then suggests a variance error of order $(n_an_b)^{-1/2}$ for each pair, which is small for current data sets. This is a heuristic and not a theorem. The scaling may be modified by temporal correlations, parameter degeneracies and the effective information available for covariance estimation: red-noise parameters are constrained mainly by the few lowest frequencies, so their estimation error can decrease much more slowly than $n_a^{-1/2}$, and need not decrease at all with cadence at a fixed baseline. The approximation should not be assumed to improve at the rate for independent observations. The reliable procedure is a parametric bootstrap: simulate null data from the fitted model, repeat the noise fit and the whitening on each simulated data set, and compare the resulting distribution of $p$-values with the uniform law. Table~\ref{tab:td} shows that factor-of-two errors in the intrinsic red noise are harmless while errors of the same size in the common process are not, so the bootstrap should vary the common-process amplitude in particular.

\section{Local efficacy and relative efficiency}
\label{sec:eff}

We compare $T$ and $D$ through their local deflection efficacies, $e_S=(\partial_\varepsilon\E_\varepsilon S|_{\varepsilon=0})^{2}/\Var_0 S$, the squared derivative of the mean with respect to the coherence-strength parameter divided by the null variance. The ratio $e_T/e_D$ in Theorem~\ref{thm:are} below measures relative local sensitivity and equals $\pi^{2}/16$ for homogeneous Gaussian noise. Its interpretation as a conventional Pitman asymptotic relative efficiency \cite{HodgesLehmann1956}, that is, as a ratio of sample sizes required for equal power, requires a specified growing-array experiment, with an agreed resource variable such as the number of pulsars, the observation span or the number of frequency bins, and a common limiting location family for both standardized statistics under local alternatives. Neither is automatic here: pulsar-pair terms share pulsars and are uncorrelated but not independent, and Sec.~\ref{sec:null} shows that the null laws can remain non-Gaussian because of eigenvalue concentration. Accordingly, we use ``ARE'' below as shorthand for the local efficacy ratio, and it should not be equated unconditionally with a ratio of required pulsar or pair counts.

Let the noise $n_{a,k}$ of pulsar $a$ at frequency $k$ be circularly symmetric with $\E|n_{a,k}|^{2}=P_{a,k}<\infty$ and a bounded density on $\mathbb{C}$, and let the background add a small, independent, complex Gaussian component $h_{a,k}$ with cross-covariance $\varepsilon\Gamma_{ab}\Phi_k$. We keep two quantities apart. The \emph{single-pulsar radial response} is
\begin{equation}
\xi_{a,k}=\frac12\,\E\big[|n_{a,k}|^{-1}\big]\sqrt{\E|n_{a,k}|^{2}},
\label{eq:xi}
\end{equation}
and the \emph{pairwise phase response} is the slope of $\E_\varepsilon\cos(\phi_{a,k}-\phi_{b,k})$ at $\varepsilon=0$. Appendix~\ref{app:sign} shows that, for a spatial sign $s=(n+h)/|n+h|$, $\E[s\,|\,h]=\frac12\E[|n|^{-1}]\,h+O(|h|^{2})$ under the stated conditions. Because the noise of the two pulsars is independent,
\begin{equation}
\E_\varepsilon\cos(\phi_{a,k}-\phi_{b,k})=\varepsilon\,\rho_{ab,k}\,\xi_{a,k}\,\xi_{b,k}+O(\varepsilon^{3/2}),
\label{eq:pairresp}
\end{equation}
so each pulsar contributes one factor $\xi$, and the pair response is $\rho\,\xi_a\xi_b$. The remainder is $o(\varepsilon)$, which is all the Pitman calculation below requires; Appendix~\ref{app:sign} shows that it is $O(\varepsilon^{3/2})$ under the stated conditions and $O(\varepsilon^{2})$ for Gaussian noise. We also write
\begin{equation}
\eta=\xi^{2}=\frac14\,\big(\E|n|^{-1}\big)^{2}\,\E|n|^{2},
\label{eq:eta}
\end{equation}
which is the quantity tabulated below. For $D$, $\E_\varepsilon\re(\hat z_a\hat z_b^{*})=\varepsilon\rho_{ab}$ and $\Var_0\re(\hat z_a\hat z_b^{*})=1/2$ for any noise law with the stated second moments, while $\Var_0\cos(\phi_a-\phi_b)=1/2$ by Theorem~\ref{thm:free}.

\begin{theorem}[Efficiency]
\label{thm:are}
With coherence weights $w=\rho$ in both statistics, the efficacies are $e_D=2\sum_{k,a<b}\rho_{ab,k}^{2}$ and $e_T=2\big(\sum_{k,a<b}\rho_{ab,k}^{2}\,\xi_{a,k}\xi_{b,k}\big)^{2}/\sum_{k,a<b}\rho_{ab,k}^{2}$, so that
\begin{equation}
\frac{e_T}{e_D}=\left[\frac{\sum_{k,a<b}\rho_{ab,k}^{2}\,\xi_{a,k}\xi_{b,k}}{\sum_{k,a<b}\rho_{ab,k}^{2}}\right]^{2}.
\end{equation}
When all pulsar-frequency coefficients share the same standardized radial noise law, $\xi_{a,k}\xi_{b,k}=\xi^{2}=\eta$ and the local efficacy ratio (ARE) of $T$ relative to $D$ is
\begin{equation}
\mathrm{ARE}=\xi^{4}=\eta^{2}.
\end{equation}
For the three noise families of interest:
\begin{enumerate}
\item Gaussian noise: $\eta=\pi/4$ and $\mathrm{ARE}=\pi^{2}/16\simeq0.617$.
\item Complex Student-$t$ noise with $\nu>2$ degrees of freedom (a Gaussian scale mixture with $\chi^{2}_\nu/\nu$ mixing):
\begin{equation}
\eta(\nu)=\frac{\pi}{2(\nu-2)}\left[\frac{\Gamma\!\left(\frac{\nu+1}{2}\right)}{\Gamma\!\left(\frac{\nu}{2}\right)}\right]^{2},
\label{eq:etat}
\end{equation}
which gives $\mathrm{ARE}=4$ for $\nu=3$, $1.93$ for $\nu=4$ and $1.40$ for $\nu=5$, crosses unity at $\nu\simeq7.6$, and tends to $\pi^{2}/16$ as $\nu\to\infty$.
\item Contaminated Gaussian noise, a fraction $\epsilon$ of coefficients with power inflated by $\kappa^{2}$:
\begin{equation}
\eta(\epsilon,\kappa)=\frac{\pi}{4}\Big(1-\epsilon+\frac{\epsilon}{\kappa}\Big)^{2}\big(1-\epsilon+\epsilon\kappa^{2}\big).
\label{eq:etac}
\end{equation}
\end{enumerate}
For every circularly symmetric noise law, $\eta\geq1/4$, so $\mathrm{ARE}\geq1/16$, with equality only for noise of constant modulus; there is no upper bound.
\end{theorem}

\begin{proof}
The efficacies follow from Eq.~\eqref{eq:pairresp} and the variances above, using that distinct terms are uncorrelated under $H_0$ for both statistics: $e_T=(\sum w\rho\xi_a\xi_b)^{2}/(\frac12\sum w^{2})$ with $w=\rho$. For the Gaussian, $|n|$ is Rayleigh with $\E|n|^{-1}=\sqrt{\pi/P}$. For the Student-$t$ case $n=g/\sqrt{W/\nu}$ with $g$ Gaussian and $W\sim\chi^{2}_\nu$, so $\E|n|^{2}=P_g\nu/(\nu-2)$ and $\E|n|^{-1}=\sqrt{\pi/P_g}\,\E\sqrt{W/\nu}=\sqrt{2\pi/(\nu P_g)}\,\Gamma(\frac{\nu+1}{2})/\Gamma(\frac{\nu}{2})$. The contaminated case follows in the same way. The lower bound follows from Jensen's inequality, $\E|n|^{-1}\geq1/\E|n|$ and $\E|n|^{2}\geq(\E|n|)^{2}$.
\end{proof}

\begin{figure*}
\centering
\includegraphics[width=0.92\textwidth]{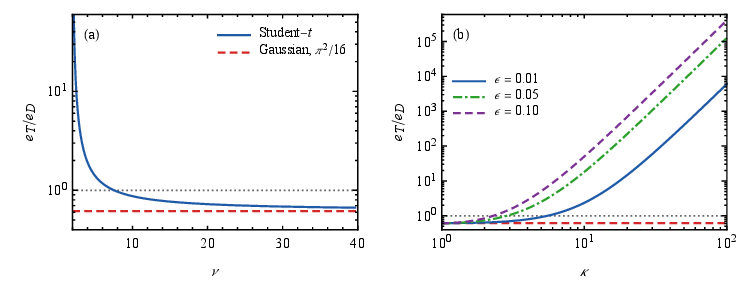}
\caption{Local efficacy ratio (ARE) of the phase statistic $T$ with respect to the deflection-optimal cross-correlation statistic $D$. (a)~Complex Student-$t$ noise as a function of the degrees of freedom $\nu$. (b)~Contaminated Gaussian noise as a function of the outlier scale $\kappa$ for three contamination fractions. The red dashed line marks the Gaussian value $\pi^{2}/16$ and the dotted line marks equal efficiency, $e_T/e_D=1$.}
\label{fig:are}
\end{figure*}

We checked Eqs.~\eqref{eq:etat} and \eqref{eq:etac} in two ways. First, computing $\E|n|^{-1}$ and $\E|n|^{2}$ by Monte Carlo with $4\times10^{6}$ samples gives $\eta=2.001$, $1.385$, $1.189$ and $0.934$ for $\nu=3,4,5,10$, against $2.000$, $1.388$, $1.185$ and $0.934$ from Eq.~\eqref{eq:etat}, and $4.26$ for $\epsilon=0.05$, $\kappa=10$, against $4.26$ from Eq.~\eqref{eq:etac}. Second, we measured the pairwise phase response of Eq.~\eqref{eq:pairresp} directly, as $\E\cos(\phi_a-\phi_b)/\rho$ for two independent pulsars sharing a weak Gaussian signal with $\rho=0.004$, from $8\times10^{7}$ pairs. This gives $\xi^{2}=0.77\pm0.02$ for Gaussian noise ($\pi/4=0.785$), $1.98$, $1.34$, $1.18$ and $0.95$ (each $\pm0.02$) for $\nu=3,4,5,10$, and $4.18\pm0.02$ for the contaminated law. The agreement is within two standard errors except for $\nu=4$ and the contaminated law, where the measured values are lower by $3\%$ and $2\%$, consistent with the $O(\varepsilon)$ relative correction of Appendix~\ref{app:sign}, which is largest when the clean part of the noise is small. The direct measurement confirms that each pulsar contributes a single factor $\xi$ to the pair response, so the ARE is $\xi^{4}=\eta^{2}$. Figure~\ref{fig:are} shows the ARE for both families.

The Gaussian value $\pi^{2}/16$ is the square of the familiar efficiency $\pi/4$ of the bivariate spatial sign under normality, because each term of $T$ is a product of two independent signs. It is the price of validity under noise misspecification. In terms of amplitude, a weak signal must be stronger by $(\pi^{2}/16)^{-1/4}\simeq1.13$ for $T$ to match the power of $D$. These are local asymptotic statements: the Pitman efficiency compares the two tests for vanishing signal strength and a growing number of pulsar pairs and frequencies, and it does not imply that $T$ is more or less powerful than $D$ at any particular finite signal amplitude. In particular an ARE above one for heavy-tailed noise does not mean that $T$ dominates $D$ for every array and amplitude. The finite-signal comparison is given by the power curves of Fig.~\ref{fig:power}, which show that the advantage of $T$ in Student-$t$ noise persists at all amplitudes simulated but is smaller than the local ARE, because at those amplitudes the lowest frequencies are not in the weak-signal regime. When the weights are misspecified, for example because the noise model used to compute $\rho_{ab,k}$ is wrong, the efficacy of $T$ is multiplied by $(\sum w\rho)^{2}/(\sum w^{2}\sum\rho^{2})\leq1$, the squared cosine of the angle between the weights and the true coherences, while the null law is unchanged.

\section{Simulations}
\label{sec:sims}

\subsection{Synthetic array}

We place $N=68$ pulsars at the sky positions encoded in the names of the NANOGrav 15 yr pulsars \cite{NG15Timing}, giving $2278$ pairs, and use $K=14$ frequencies with $T_{\rm obs}=15$ yr, as in the NANOGrav background search \cite{NG15GWB}. Each pulsar has white noise with a per-epoch level drawn log-uniformly between $0.2$ and $2\,\mu$s and between 80 and 250 epochs, and 23 randomly chosen pulsars have intrinsic power-law red noise with amplitudes log-uniform between $3\times10^{-15}$ and $3\times10^{-14}$ and spectral indices uniform between $1.5$ and $5$. The white-noise power is multiplied by a common factor of 120 so that the expected deflection signal-to-noise ratio of $D$ is $5$ at $A_{\rm gw}=2.4\times10^{-15}$, $\gamma=13/3$; the factor stands in for the dispersion-measure noise and timing-model losses of real data and brings the sensitivity close to that of current arrays. The null hypothesis contains a CURN with the same amplitude and index. Both statistics use the coherence weights $w_{ab,k}=\rho_{ab,k}$ of Eq.~\eqref{eq:coh}.

\subsection{Null tail}

\begin{figure}
\centering
\includegraphics[width=\columnwidth]{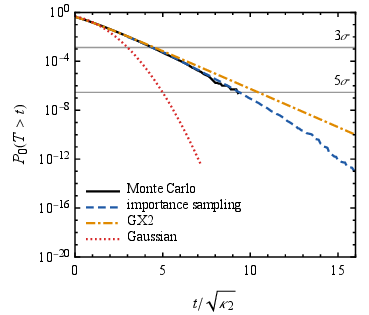}
\caption{Null survival function of the standardized phase statistic for the synthetic 68-pulsar array. The exact null is estimated by direct Monte Carlo over independent uniform phases and by importance sampling (Appendix~\ref{app:is}). The generalized chi-squared (GX2) surrogate is computed by characteristic-function inversion. The dotted curve is the Gaussian approximation. Horizontal lines mark the one-sided $3\sigma$ and $5\sigma$ false-alarm probabilities.}
\label{fig:tail}
\end{figure}

Figure~\ref{fig:tail} shows the null survival function of the standardized statistic $T/\sqrt{\kappa_2}$. The direct Monte Carlo estimate uses $4\times10^{6}$ draws of uniform phases and the importance-sampling estimate uses $1.2\times10^{6}$ weighted draws; the two agree wherever the direct estimate rests on more than a few events, and the sampler is validated against $4\times10^{7}$ direct draws on a reduced array in Appendix~\ref{app:is}. The Gaussian approximation fails badly. The $3\sigma$-equivalent false-alarm probability $1.35\times10^{-3}$ is reached at $T/\sqrt{\kappa_2}=4.4$, and the $5\sigma$-equivalent value $2.87\times10^{-7}$ at $T/\sqrt{\kappa_2}=9.4$; the uncertainty of this threshold over independent importance-sampling runs is given in Appendix~\ref{app:is}. These thresholds belong to this array and these weights; a different array, spectrum or weighting has a different null law, which must be recomputed. Quoting $T/\sqrt{\kappa_2}$ as a number of standard deviations would therefore overstate the significance by a large factor. The GX2 surrogate of Eq.~\eqref{eq:gx2} has the exact skewness, $1.03$, a slightly larger excess kurtosis, $1.96$ against $1.67$, and a heavier tail at every threshold computed here. At $T/\sqrt{\kappa_2}=9.4$ it gives $1.3\times10^{-6}$ instead of $2.9\times10^{-7}$, so for this array it is conservative; as discussed after Proposition~\ref{prop:gx2}, this is an empirical observation and not a general bound.

\subsection{Calibration under noise misspecification}
\label{sec:calib}

We simulate $5\times10^{5}$ null data sets in each of four scenarios. The analyst always uses the same Gaussian noise model, with the intrinsic noise and CURN powers described above, to build the weights of both statistics and to compute the null distribution of $D$, which we tabulate from $2\times10^{6}$ simulations under that model; this is the GX2 null of Ref.~\cite{Hazboun2023} evaluated exactly. The null distribution of $T$ is the uniform-phase distribution. The scenarios are: (a) data generated from the analyst's model; (b) ten pulsars that the model treats as white carry unmodeled red noise with $A=1.5\times10^{-14}$, $\gamma=3.5$; (c) the intrinsic noise is complex Student-$t$ with $\nu=3$, rescaled to the modeled variance; (d) the intrinsic noise is contaminated Gaussian with $\epsilon=0.05$ and $\kappa=10$, rescaled to the modeled variance. In (c) and (d) the second moments are exactly right, so only the shape of the noise law is misspecified.

\begin{figure*}
\centering
\includegraphics[width=0.85\textwidth]{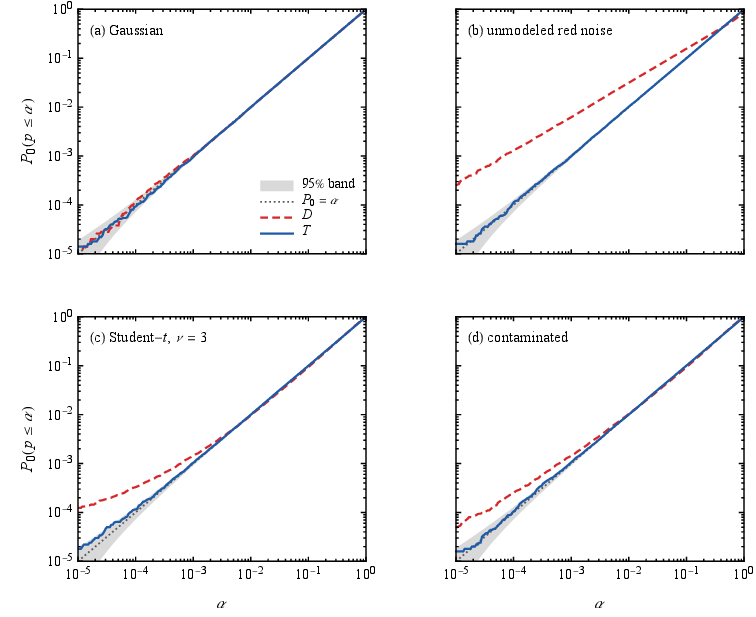}
\caption{Calibration of the cross-correlation statistic $D$ (dashed) and the phase statistic $T$ (solid) under the four noise scenarios (a) to (d) of Sec.~\ref{sec:calib} for the synthetic 68-pulsar array. Each panel shows the fraction of $5\times10^{5}$ null realizations whose $p$-value is at most the nominal false-alarm probability $\alpha$. The dotted diagonal is perfect calibration, and the grey band is the pointwise $95\%$ binomial sampling band around it.}
\label{fig:calib}
\end{figure*}

Figure~\ref{fig:calib} and Table~\ref{tab:calib} give the fraction of null data sets with $p\leq\alpha$. With the correct model both statistics are calibrated. Unmodeled red noise inflates the false-alarm rate of $D$ by a factor of $3.2$ at $\alpha=10^{-2}$, $6.2$ at $10^{-3}$ and $12.9$ at $10^{-4}$, and the inflation grows toward the tail where detection claims are made. Heavy-tailed noise with correct variances leaves $D$ calibrated near $\alpha=10^{-2}$ but inflates its rate by factors of $1.5$ at $10^{-3}$ and $2.5$ to $3.3$ at $10^{-4}$. In all four scenarios $T$ is calibrated within the binomial sampling error, as Theorem~\ref{thm:free} requires.

\begin{table}
\caption{Empirical false-alarm rates $P_0(p\leq\alpha)$ from $5\times10^{5}$ null realizations per scenario. The binomial standard error at $\alpha=10^{-4}$ is $1.4\times10^{-5}$.}
\label{tab:calib}
\centering
\resizebox{\columnwidth}{!}{%
\begin{tabular}{|c|c|c|c|c|c|c|}
\hline
 & \multicolumn{3}{c|}{$D$} & \multicolumn{3}{c|}{$T$}\\
\cline{2-7}
Scenario & $10^{-2}$ & $10^{-3}$ & $10^{-4}$ & $10^{-2}$ & $10^{-3}$ & $10^{-4}$\\
\hline
(a) Gaussian, correct & 0.0099 & 0.0010 & 0.00012 & 0.0100 & 0.0010 & 0.00009\\
\hline
(b) unmodeled red & 0.0316 & 0.0062 & 0.00129 & 0.0102 & 0.0010 & 0.00011\\
\hline
(c) Student-$t$, $\nu=3$ & 0.0097 & 0.0014 & 0.00033 & 0.0099 & 0.0010 & 0.00012\\
\hline
(d) contaminated & 0.0104 & 0.0015 & 0.00025 & 0.0101 & 0.0010 & 0.00010\\
\hline
\end{tabular}}
\end{table}

\subsection{Power}

\begin{figure*}
\centering
\includegraphics[width=0.92\textwidth]{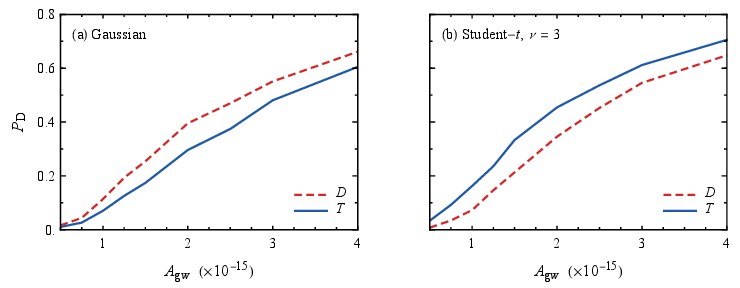}
\caption{Detection probability at the $3\sigma$-equivalent false-alarm probability as a function of the background amplitude, for (a)~Gaussian intrinsic noise and (b)~Student-$t$ intrinsic noise with $\nu=3$; $D$ is dashed and $T$ solid. Both statistics are calibrated against their exact null distributions and use oracle coherence weights.}
\label{fig:power}
\end{figure*}

To compare power on equal terms we calibrate both statistics exactly: the threshold of $D$ is taken from $1.5\times10^{5}$ simulations of the true null, which is only possible in a simulation, and the threshold of $T$ from $1.5\times10^{5}$ uniform-phase draws. Both use oracle coherence weights. Figure~\ref{fig:power} shows the detection probability at the $3\sigma$-equivalent level $\alpha=1.35\times10^{-3}$ from $6000$ signal realizations per amplitude. In Gaussian noise $D$ is more powerful, as expected: at $A_{\rm gw}=2\times10^{-15}$ the detection probabilities are $0.40$ for $D$ and $0.30$ for $T$, and the amplitude needed for $50\%$ power is larger for $T$ by a factor of about $1.17$, close to the weak-signal prediction $1.13$ of Sec.~\ref{sec:eff}. In Student-$t$ noise with $\nu=3$ the order reverses at every amplitude: at $A_{\rm gw}=10^{-15}$ the detection probabilities are $0.07$ for $D$ and $0.16$ for $T$, and at $A_{\rm gw}=2\times10^{-15}$ they are $0.35$ and $0.45$. The gain is smaller than the local ARE of $4$ because at these amplitudes the lowest frequencies are in the intermediate- and strong-signal regimes \cite{Siemens2013}, where the background itself, which is Gaussian, contributes much of the variance. Neither statistic exceeds about $70\%$ power at $A_{\rm gw}=4\times10^{-15}$ at this threshold, a reminder that the heavy null tail of Fig.~\ref{fig:tail} applies to $D$ as well.

\begin{figure*}
\centering
\includegraphics[width=0.85\textwidth]{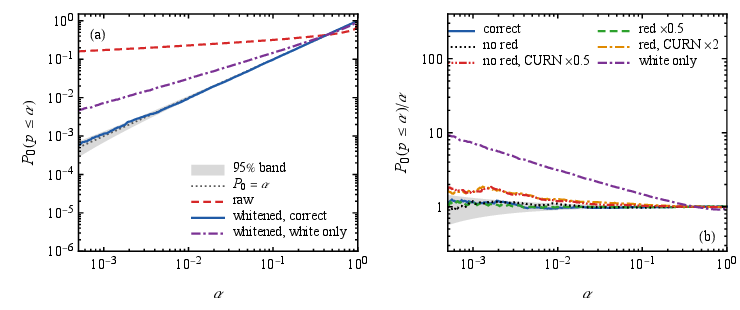}
\caption{Calibration of the phase statistic in the time-domain simulation with irregular sampling, heteroscedastic white noise, off-grid red noise and a quadratic timing-model fit. (a)~Fraction of $4\times10^{4}$ null realizations with $p\leq\alpha$ for raw coefficients and for whitening with the correct model and with the most misspecified (white-only) model; the grey band is the $95\%$ binomial sampling band around the nominal rate. Whitening is rank aware. (b)~Ratio of the empirical to the nominal false-alarm rate for all six whitening models of Table~\ref{tab:td}. With $4\times10^{4}$ realizations the expected number of null exceedances is $40$ at $\alpha=10^{-3}$ and $20$ at the left edge of the plot, so ratios below $\alpha\approx10^{-3}$ rest on a few tens of events and are noisy; the grey band shows the corresponding sampling range for a correctly calibrated test. Conclusions in the text are drawn at $\alpha\geq10^{-3}$.}
\label{fig:td}
\end{figure*}

\subsection{Time-domain test}
\label{sec:td}

The frequency-domain model satisfies Assumption 2 by construction. To test the statistic on data that do not, we simulate 23 pulsars, every third pulsar of the NANOGrav 15 yr list, in the time domain. Each pulsar has a baseline between 8 and 15 yr with monthly epochs, timing jitter of four days and $15\%$ of epochs missing, a per-TOA uncertainty that varies log-normally by $30\%$ around a pulsar-specific level, and, for a random $35\%$ of pulsars, red noise generated on a frequency grid four times finer than the analysis grid. The background and the CURN are generated on the same fine grid, so their power below $1/T_{\rm obs}$ leaks into the analysis band. Each realization is fitted jointly for a quadratic spin-down model and the $2K$ Fourier amplitudes by weighted least squares.

The raw Fourier coefficients are strongly non-circular, with a mean $|m_{a,k}|=0.55$, because the low-frequency sine and cosine terms are partly degenerate with the spin-down fit. Figure~\ref{fig:td} shows that $T$ computed from them is badly miscalibrated, with a false-alarm rate of $0.09$ at $\alpha=10^{-3}$. This is a direct demonstration that the distribution-free guarantee does not survive realistic timing-model fitting by itself.

We then whiten each pulsar's $2K$ coefficients with Eq.~\eqref{eq:rankwhite} under six different covariance models and compute the weights from the same model. All $28$ dimensions are retained for the 11 pulsars with baselines of $12.2$ yr or more; for the 12 pulsars with baselines between $8.1$ and $11.9$ yr between $8$ and $15$ of the $28$ are retained. Table~\ref{tab:td} gives the empirical false-alarm rates from $4\times10^{4}$ null realizations, with $95\%$ Wilson intervals. With the correct model the rates are consistent with nominal at all three levels. Halving the intrinsic red noise, or omitting it altogether, leaves the calibration essentially unchanged: the red noise of individual pulsars is a small part of the low-frequency power once the common process is included. Errors in the common process matter more. Doubling it, or omitting the red noise and halving it, inflates the rate by factors of $1.2$ to $1.3$ at $\alpha=10^{-2}$ and $1.6$ at $\alpha=10^{-3}$, with intervals that exclude the nominal value. A white-noise-only whitening, which ignores both the red noise and the common process, is badly wrong, with rates of $0.031$ at $\alpha=10^{-2}$ and $0.0073$ at $\alpha=10^{-3}$. The calibration of $T$ in this setting is therefore approximate and model dependent. It degrades smoothly and at second order as the whitening model departs from the truth, much more gently than the calibration of $D$ in Sec.~\ref{sec:calib}, but it needs a whitening model that includes the common red process at roughly the right level. Since that level can be estimated from the coefficient amplitudes, this is a modest requirement, but it is a requirement.

The mean $|m_{a,k}|$ in Table~\ref{tab:td} does not capture the cross-frequency moments $c_{a,kk'}$ and $d_{a,kk'}$ of Eq.~\eqref{eq:varnc}, so we also estimated these from the whitened null coefficients, using $2\times10^{4}$ realizations, for which the sampling floor of the moduli is about $0.007$. With the correct model the moments are at this floor: the mean $|c_{a,kk'}|$ over pulsars and frequency pairs with $k\neq k'$ is $0.006$ and the largest value is $0.021$, as the exact-whitening argument requires. With the misspecified models they grow, reaching mean values of $0.02$, $0.05$ and $0.12$ for the `red, CURN $\times2$', `no red, CURN $\times0.5$' and white-only models. Evaluating Eq.~\eqref{eq:varnc} with all estimated moments predicts null variances of $T$ equal to $1.061$, $1.081$ and $1.581$ times the uniform-phase value for these three models, against empirical values of $1.083$, $1.075$ and $1.576$. Within-frequency terms alone predict $1.003$, $1.005$ and $1.052$, so under misspecification the cross-frequency terms account for most of the variance error. A small $|m_{a,k}|$ is therefore not a sufficient diagnostic by itself, and the cross-frequency moments should be checked as part of step (vi) of the recipe in Sec.~\ref{sec:disc}.

The truncation tolerance trades retained information against numerical accuracy. Table~\ref{tab:tau} repeats the analysis with the correct model for $\tau=10^{-10}$, $10^{-11}$ and $10^{-12}$, using $4\times10^{4}$ null realizations and $6000$ signal realizations at two background amplitudes, $2.4$ and $4.8\times10^{-15}$. At nominal $\alpha=10^{-3}$ the observed false-alarm rates for $\tau=10^{-10}$, $10^{-11}$ and $10^{-12}$ are $0.0007$, $0.0009$ and $0.0012$, with $95\%$ Wilson intervals $[0.0005,0.0010]$, $[0.0007,0.0013]$ and $[0.0009,0.0016]$; the corresponding binomial standard errors are $1.3$, $1.5$ and $1.7\times10^{-4}$. All three are statistically consistent with the nominal rate at this Monte Carlo resolution, and the differences between them are not significant; they should not be read as establishing exact equality across tolerances, which is guaranteed only by the null argument under a correctly specified model. Detection power is more sensitive to $\tau$. Raising $\tau$ from $10^{-12}$ to $10^{-10}$ reduces the total number of retained dimensions from $435$ to $344$ of $644$, the loss falling entirely on the 14 pulsars with baselines shorter than $12.5$ yr, and lowers the detection probability at $\alpha=10^{-2}$ from $0.148$ to $0.082$ at $A_{\rm gw}=2.4\times10^{-15}$ and from $0.310$ to $0.193$ at $4.8\times10^{-15}$. At $A_{\rm gw}=4.8\times10^{-15}$ and $\alpha=10^{-3}$ it rises from $0.062$ $[0.056,0.068]$ to $0.118$ $[0.110,0.126]$ as the retained rank increases, a difference far outside the binomial uncertainty, although the three power estimates share the same simulated signals and are therefore positively correlated. The discarded directions therefore do carry part of the correlated signal. We select $\tau$ by balancing numerical conditioning against preservation of signal-bearing directions, and validate the resulting null calibration separately. With raw least-squares coefficients the short-baseline pulsars contribute little even at $\tau=10^{-12}$; estimating the coefficients with a Gaussian-process prior, as in standard PTA analyses, improves their conditioning and would be the natural choice for real data.

The rank-aware construction matters. In an earlier version of this test we regularized $\bm C_a$ by raising eigenvalues below $10^{-10}\lambda_{\max}$ to that level instead of using Eq.~\eqref{eq:rankwhite}. With the correct model the within-frequency diagnostic then looked acceptable, $|m_{a,k}|=0.05$, but the cross-frequency moments of the 14 short-baseline pulsars were large, with mean $|c_{a,kk'}|=0.19$ and maximum $0.96$, because for those pulsars 20 to 23 of the 28 eigenvalues had been clipped, more than the rank-aware threshold discards. The false-alarm rates happened to remain close to nominal, since these moments enter Eq.~\eqref{eq:varnc} through products over pairs and largely cancel, but the coefficients were not circular, and that agreement could not be relied on in other arrays.

\begin{table}
\caption{Empirical false-alarm rates of $T$ in the time-domain simulation for six whitening models, using rank-aware whitening, from $4\times10^{4}$ null realizations each, with $95\%$ Wilson intervals. The last column is the mean residual non-circularity $|m_{a,k}|$ after whitening; the raw coefficients have $0.55$.}
\label{tab:td}
\centering
\resizebox{\columnwidth}{!}{%
\begin{tabular}{|c|c|c|c|c|}
\hline
Model & $\alpha=0.1$ & $10^{-2}$ & $10^{-3}$ & $|m|$\\
\hline
Correct & 0.098 & 0.0095 & 0.0012 & 0.02\\
 & {\footnotesize[0.095, 0.101]} & {\footnotesize[0.0086, 0.0106]} & {\footnotesize[0.0009, 0.0015]} & \\
\hline
Red $\times0.5$ & 0.100 & 0.0099 & 0.0011 & 0.02\\
 & {\footnotesize[0.097, 0.103]} & {\footnotesize[0.0090, 0.0109]} & {\footnotesize[0.0008, 0.0015]} & \\
\hline
No red & 0.097 & 0.0110 & 0.0012 & 0.04\\
 & {\footnotesize[0.094, 0.100]} & {\footnotesize[0.0100, 0.0120]} & {\footnotesize[0.0009, 0.0016]} & \\
\hline
Red, CURN $\times2$ & 0.107 & 0.0126 & 0.0016 & 0.03\\
 & {\footnotesize[0.104, 0.110]} & {\footnotesize[0.0116, 0.0138]} & {\footnotesize[0.0013, 0.0020]} & \\
\hline
No red, CURN $\times0.5$ & 0.103 & 0.0118 & 0.0016 & 0.06\\
 & {\footnotesize[0.100, 0.106]} & {\footnotesize[0.0108, 0.0130]} & {\footnotesize[0.0012, 0.0020]} & \\
\hline
White only & 0.147 & 0.0313 & 0.0073 & 0.11\\
 & {\footnotesize[0.143, 0.150]} & {\footnotesize[0.0297, 0.0331]} & {\footnotesize[0.0065, 0.0082]} & \\
\hline
\end{tabular}}
\end{table}

\begin{table}
\caption{Effect of the rank-truncation tolerance $\tau$ for the time-domain simulation with the correct whitening model: total retained dimensions (of $644$), false-alarm rate at $\alpha=10^{-3}$ from $4\times10^{4}$ null realizations, and detection probability $P_D$ at $\alpha=10^{-2}$ (in parentheses, $\alpha=10^{-3}$) from $6000$ signal realizations at $A_{\rm gw}=2.4$ and $4.8\times10^{-15}$. Wilson $95\%$ intervals: false-alarm rates $[0.0005,0.0010]$, $[0.0007,0.0013]$, $[0.0009,0.0016]$; detection probabilities at most $\pm0.012$ at $\alpha=10^{-2}$ and $\pm0.008$ at $\alpha=10^{-3}$.}
\label{tab:tau}
\centering
\begin{tabular}{|c|c|c|c|c|}
\hline
$\tau$ & Dims & FAR at $10^{-3}$ & $P_D$, $2.4\times10^{-15}$ & $P_D$, $4.8\times10^{-15}$\\
\hline
$10^{-10}$ & 344 & 0.0007 & 0.082 (0.017) & 0.193 (0.062)\\
\hline
$10^{-11}$ & 374 & 0.0009 & 0.098 (0.020) & 0.218 (0.069)\\
\hline
$10^{-12}$ & 435 & 0.0012 & 0.148 (0.035) & 0.310 (0.118)\\
\hline
\end{tabular}
\end{table}

\subsection{Correlated nuisance processes}
\label{sec:nuis}

Clock errors produce a monopolar correlation, $\Gamma^{\rm mono}_{ab}=1$, and errors in the solar-system ephemeris a dipolar one, $\Gamma^{\rm dip}_{ab}=\cos\zeta_{ab}$ \cite{Tiburzi2016}. Both violate Assumption 1, so no phase statistic is distribution free in their presence. Because the local response of $T$ is linear in the coherence pattern [Eq.~\eqref{eq:pairresp}], a weight vector that is orthogonal to the monopole and dipole patterns makes $T$ insensitive to these processes to first order. The construction is as follows. At frequency $k$ arrange the $M=N(N-1)/2$ pair weights in a vector $\bm r_k\in\mathbb{R}^{M}$ with entries $\rho_{ab,k}$, $a<b$, and form the $M\times2$ matrix $\bm B_k$ whose columns have entries $\Phi_k/\sqrt{P_{a,k}P_{b,k}}$ and $\cos\zeta_{ab}\,\Phi_k/\sqrt{P_{a,k}P_{b,k}}$, the coherences that a monopole and a dipole with the background spectrum would produce. With the unweighted Euclidean inner product over pairs, $\langle\bm u,\bm v\rangle=\sum_{a<b}u_{ab}v_{ab}$, the projected weights are
\begin{equation}
\bm w_k^{\perp}=\bm r_k-\bm B_k\bm c_k,\qquad \bm c_k=(\bm B_k^{\top}\bm B_k)^{-1}\bm B_k^{\top}\bm r_k ,
\label{eq:proj}
\end{equation}
so that $\bm B_k^{\top}\bm w_k^{\perp}=0$. The Euclidean product is the right one because, by Eq.~\eqref{eq:pairresp} with a common noise law, the local response of $T$ to a process with coherence vector $\bm m_k$ is proportional to $\sum_k\langle\bm w_k,\bm m_k\rangle$; with pulsar-dependent noise laws the product should carry the factors $\xi_{a,k}\xi_{b,k}$. Projecting at each frequency separately removes the first-order response for any nuisance spectrum, at the price of two constraints per frequency; a single projection on the stacked vector over all frequencies would use only two constraints but would assume the nuisance spectrum. The normalization of the columns of $\bm B_k$ does not affect $\bm w_k^{\perp}$. The projected weights are deterministic given the noise model, so Theorem~\ref{thm:free} and Proposition~\ref{prop:weights} apply to them unchanged. This is the phase analogue of the multiple-component optimal statistic \cite{Sardesai2023}. For the 68-pulsar array the projected weights retain a fraction $0.87$ of the local efficacy, the squared cosine of Sec.~\ref{sec:eff}.

We add to the null data of Sec.~\ref{sec:calib} a monopolar process, a dipolar process, or both, each with the background spectral shape and amplitude $10^{-15}$, and compute $p$-values from the uniform-phase null of each weight set. Table~\ref{tab:nuis} gives the results from $2\times10^{5}$ null realizations per case. With HD weights the monopole inflates the false-alarm rate by factors of $11$ and $33$ at $\alpha=10^{-2}$ and $10^{-3}$, and the dipole by $5$ and $10$. Projection reduces these factors to between $1.6$ and $2.5$ for either process alone and to $2.5$ and $3.8$ when both are present. This residual inflation is a limitation of the method: projection removes only the first-order response, and the test with projected weights is not calibrated in the presence of correlated nuisance processes. Repeating the null simulation with nuisance amplitudes of $0.5$, $1$ and $2\times10^{-15}$ ($10^{5}$ realizations each) shows how this inflation scales. At $\alpha=10^{-3}$ the projected-weight rates are $0.0016$, $0.0024$ and $0.0035$ for the monopole and $0.0012$, $0.0019$ and $0.0027$ for the dipole, while with HD weights the monopole gives $0.0039$, $0.033$ and $0.28$. The residual inflation of the projected test thus grows slowly with the nuisance amplitude, whereas that of the unprojected test grows rapidly. Projection is therefore a mitigation, not a substitute for modeling clock and ephemeris errors when their amplitude is comparable to that of the background. Table~\ref{tab:projpow} gives the detection probability at the $3\sigma$-equivalent level for HD signals over a range of amplitudes, with the weights held fixed at their $A_{\rm gw}=2.4\times10^{-15}$ values and the signal added to the CURN of the null data. Over the whole range the projection lowers the detection probability by $7$ to $13\%$ in relative terms for $A_{\rm gw}\geq10^{-15}$, consistent with the local efficacy ratio of $0.87$; at $A_{\rm gw}=5\times10^{-16}$ both statistics are close to the false-alarm level.

\begin{table*}
\begin{minipage}[t]{0.49\textwidth}
\caption{False-alarm rates with correlated nuisance processes of amplitude $10^{-15}$, for HD coherence weights and for weights projected away from monopole and dipole patterns. $2\times10^{5}$ null realizations per row; the binomial standard error at $\alpha=10^{-3}$ is $7\times10^{-5}$.}
\label{tab:nuis}
\centering
\begin{tabular}{|c|c|c|c|c|}
\hline
 & \multicolumn{2}{c|}{HD weights} & \multicolumn{2}{c|}{Projected weights}\\
\cline{2-5}
Nuisance & $10^{-2}$ & $10^{-3}$ & $10^{-2}$ & $10^{-3}$\\
\hline
None & 0.0100 & 0.0010 & 0.0100 & 0.0010\\
\hline
Monopole & 0.108 & 0.0333 & 0.0192 & 0.0025\\
\hline
Dipole & 0.053 & 0.0096 & 0.0162 & 0.0019\\
\hline
Both & 0.181 & 0.0647 & 0.0245 & 0.0038\\
\hline
\end{tabular}
\end{minipage}\hfill
\begin{minipage}[t]{0.47\textwidth}
\caption{Detection probability at $\alpha=1.35\times10^{-3}$ with HD and projected weights, from $6000$ signal realizations per amplitude (binomial standard error at most $0.0065$). Weights are fixed at their $A_{\rm gw}=2.4\times10^{-15}$ values and the signal is added to the CURN of the null data.}
\label{tab:projpow}
\centering
\begin{tabular}{|c|c|c|c|}
\hline
$A_{\rm gw}\ [\times10^{-15}]$ & HD weights & Projected & Relative loss\\
\hline
0.5 & 0.004 & 0.002 & \\
\hline
1.0 & 0.014 & 0.012 & 11\%\\
\hline
1.5 & 0.050 & 0.044 & 11\%\\
\hline
2.0 & 0.116 & 0.101 & 13\%\\
\hline
2.5 & 0.194 & 0.170 & 12\%\\
\hline
3.0 & 0.299 & 0.272 & 9\%\\
\hline
3.5 & 0.385 & 0.353 & 8\%\\
\hline
4.0 & 0.443 & 0.403 & 9\%\\
\hline
5.0 & 0.552 & 0.511 & 7\%\\
\hline
\end{tabular}
\end{minipage}
\end{table*}

\subsection{Weights estimated from the data}
\label{sec:estw}

To test Proposition~\ref{prop:weights} we estimate the noise power of each pulsar from the same data, using only amplitudes: $\hat P_{a,k}$ is $|z_{a,k}|^{2}$ averaged over the neighbouring frequency bins. The weights are $\Gamma_{ab}\Phi_k/\sqrt{\hat P_{a,k}\hat P_{b,k}}$, and the $p$-value of each data set is computed from $1000$ uniform-phase draws with that data set's own weights. As a contrast we also let the analyst choose the spectral index of the weights, among five values from $3$ to $17/3$, by maximizing the standardized $T$ on the data and then use the same uniform-phase null without accounting for the choice. From $4000$ null data sets, the amplitude-estimated weights give false-alarm rates of $0.012$, $0.052$ and $0.105$ at $\alpha=0.01$, $0.05$ and $0.1$, consistent with nominal within $1.4$ binomial standard errors, as Proposition~\ref{prop:weights} requires. Choosing the spectral index by maximizing $T$ gives $0.013$, $0.055$ and $0.111$: the inflation is small because the five weight sets are nearly collinear, but it is not guaranteed to be. A more aggressive data-dependent choice, the best of ten random half-arrays selected by maximizing the standardized $T$, gives $0.086$, $0.32$ and $0.51$ from $2000$ data sets, an inflation of about a factor of nine at $\alpha=0.01$. Any selection that looks at the phases must therefore be repeated inside the null simulation.

\section{Application to the NANOGrav 15-year data}
\label{sec:ng15}

We now apply the statistic to real timing data. The application tests the three situations of Sec.~\ref{sec:model} in practice: whitening must restore Assumption 2 for real timing models (Sec.~\ref{sec:noncirc}), the noise parameters are estimated from the same data (Sec.~\ref{sec:estwhite}), and correlated processes other than the background may be present (Sec.~\ref{sec:nuis}). Throughout, $D$ denotes the cross-correlation statistic of Eq.~\eqref{eq:D} computed in whitened coordinates, which coincides with the optimal statistic of the NANOGrav analysis.

\subsection{Data, coefficients and noise models}
\label{sec:ngdata}

We use the 67 pulsars of the NANOGrav 15-year background analysis \cite{NG15GWB}, built from the narrowband timing models and arrival times of the public data release, version 2.0.0 \cite{NG15Timing,NG15zenodo}, with PINT \cite{PINT}, the DE440 ephemeris and the TT(BIPM2019) time scale. The white-noise parameters are those of the release timing models, and the NANOGrav noise samples are those distributed with the background analysis \cite{NG15tutorial}. Appendix~\ref{app:ngnum} describes the data preparation and its comparison with the NANOGrav analysis files. For pulsar $a$ we take as coefficients the timing-model-marginalized, inverse-covariance-weighted projections of the residuals on the Fourier basis,
\begin{equation}
\bm x_a=\bm F^{\top}\bm\Sigma_a^{-1}\bm r_a,\qquad \bm C_a=\bm F^{\top}\bm\Sigma_a^{-1}\bm F,
\label{eq:ngx}
\end{equation}
where $\bm r_a$ are the residuals, $\bm F$ holds the cosine and sine at the $K=14$ frequencies $k/T_{\rm span}$ ($T_{\rm span}=16.0$ yr), and $\bm\Sigma_a$ contains the NANOGrav white noise, intrinsic red noise on $30$ frequencies and the CURN on $14$ frequencies. Under the null hypothesis $\bm x_a$ has covariance $\bm C_a$ and different pulsars are independent. The generalized least-squares estimate of the Fourier amplitudes is $\bm C_a^{-1}\bm x_a$, with covariance $\bm C_a^{-1}$, and whitening it gives $\bm C_a^{-1/2}\bm x_a$, the same vector as whitening $\bm x_a$ directly; Eq.~\eqref{eq:ngx} is therefore the natural input to the whitening of Sec.~\ref{sec:noncirc}. Our main noise model (ML) is the maximum-likelihood fit of all red-noise parameters with the CURN index fixed at $\gamma=13/3$, computed from the same sufficient statistics (Appendix~\ref{app:ngnum}); it improves the likelihood of the NANOGrav ML sample by $\Delta\ln L=24$. We also use the NANOGrav ML sample and the maximum-posterior sample of the NANOGrav CURN chain with varied $\gamma$ (MAP). With the same noise model, our inputs reproduce the optimal-statistic signal-to-noise ratio obtained from the NANOGrav analysis files to $0.3\%$.

\subsection{Whitening, pairing and the statistics}
\label{sec:ngwhite}

Each pulsar is whitened in the eigenbasis of $\bm C_a=\bm V_a\bm\Lambda_a\bm V_a^{\top}$, keeping the $r_a$ eigenvectors with $\lambda>10^{-12}\lambda_{\max}$, the tolerance of Sec.~\ref{sec:noncirc}. This retains $1288$ of $1876$ dimensions; the rest are degenerate combinations of sinusoids and timing-model terms. All covariances are computed from an orthogonal projection of the timing model and a singular value decomposition of the whitened basis, so that the whitening reproduces the identity to $2.4\times10^{-5}$ in every retained direction (Appendix~\ref{app:ngnum}). With $\bm\Phi$ the diagonal background spectrum on the $28$ basis functions we set
\begin{equation}
\bm y_a=\bm\Lambda_{r,a}^{-1/2}\bm V_{r,a}^{\top}\bm x_a,\qquad \bm R_a=\bm\Lambda_{r,a}^{-1/2}\bm V_{r,a}^{\top}\bm C_a\bm\Phi^{1/2},
\label{eq:ngy}
\end{equation}
so that $\bm y_a\sim\mathcal N(\bm0,\bm I_{r_a})$ under the null hypothesis, and under a background with overlap reduction function $\Gamma_{ab}$, $\mathrm{Cov}(\bm y_a,\bm y_b)=\Gamma_{ab}\bm R_a\bm R_b^{\top}$ for $a\neq b$.

\begin{figure}[t]
\includegraphics[width=\columnwidth]{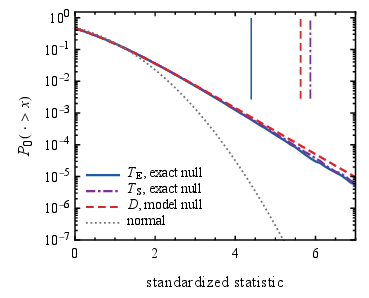}
\caption{Reference survival functions of the standardized phase statistics $T_{\rm E}$ and $T_{\rm S}$ (uniform phases) and of the standardized cross-correlation statistic $D$ (Gaussian noise model) for the NANOGrav 15-year array and the ML noise model. The dotted curve is the standard normal. Vertical lines mark the observed values ($T_{\rm S}$: median over completions).}
\label{fig:ngnull}
\end{figure}

A phase requires a pair of whitened components. With real timing models the eigenvectors of $\bm C_a$ mix frequencies, so the whitened components are not labeled by single frequencies and Eq.~\eqref{eq:T} has to be generalized. We use two constructions fixed in advance. In construction E the components are paired in order of eigenvalue, which is deterministic; for the $34$ pulsars with odd $r_a$ we drop the retained direction with the smallest eigenvalue. In construction S the coefficients are whitened with the rank-aware symmetric map of Eq.~\eqref{eq:rankwhite}, which keeps each pair labeled by its frequency, and the undetermined directions are completed by independent Gaussian draws (Appendix~\ref{app:ngS}). Writing $\bm s_a$ for $\bm y_a$ with every pair scaled to unit length, the statistics are
\begin{align}
D&=\frac12\sum_{a\neq b}\Gamma_{ab}\,(\bm R_a^{\top}\bm y_a)\cdot(\bm R_b^{\top}\bm y_b),\nonumber\\
T&=\frac12\sum_{a\neq b}\Gamma_{ab}\,(\bm R_a^{\top}\bm s_a)\cdot(\bm R_b^{\top}\bm s_b).
\label{eq:ngTD}
\end{align}
The phase statistic is a sum over pulsar pairs of bilinear forms in unit two-vectors, that is, a function of the phases alone, so Theorem~\ref{thm:free} applies to it unchanged. When every $2\times2$ block of $\bm R_a\bm R_b^{\top}$ is diagonal over frequencies and proportional to the identity it reduces to Eq.~\eqref{eq:T} with $w_{ab,k}$ equal to $\Gamma_{ab}$ times the block scale. Without truncation $D$ equals the numerator of the optimal statistic, and its standardized value coincides with the optimal-statistic signal-to-noise ratio ($5.69$ for the NANOGrav ML sample). If the phases are independent and uniform, $\E_0T=0$ and
\begin{equation}
\Var_0T=\frac14\sum_{a<b}\Gamma_{ab}^2\,\|\bm R_a\bm R_b^{\top}\|_F^2 .
\label{eq:ngvar}
\end{equation}
The full reference law is obtained from $4\times10^{6}$ uniform-phase draws; the null law of $D$ follows from the eigenvalues of its quadratic form under the Gaussian model \cite{Hazboun2023}. Statistics are quoted in units of their null standard deviations, and Fig.~\ref{fig:ngnull} shows the reference survival functions. As for the synthetic array (Sec.~\ref{sec:null}), they are far from normal.

Construction S involves an auxiliary randomization. We remove most of it by quoting $p_{\rm agg}=\min\{1,2\bar p\}$, twice the mean $p$-value over $M=100$ independent completions, which is a valid $p$-value under arbitrary dependence among the single-completion $p$-values whenever each of them is valid \cite{VovkWang2020}.

\subsection{Significance and bootstrap calibration}
\label{sec:ngsig}

Table~\ref{tab:ng} lists the results. For the ML model, $T_{\rm E}=4.40$ with fixed-model uniform-phase reference probability $p=6.2\times10^{-4}$ ($3.2\sigma$), $T_{\rm S}$ has median $5.87$ over completions and $p_{\rm agg}=3.1\times10^{-4}$ ($3.4\sigma$), and $D=5.63$ with $p=9.4\times10^{-5}$ ($3.7\sigma$). The median single-completion $p$-value of $T_{\rm S}$ is $5\times10^{-5}$. A normal approximation would assign $T_{\rm E}=4.40$ a significance of $4.4\sigma$ instead of $3.2\sigma$, so significances must be quoted from the reference law.

\begin{table}[t]
\caption{Standardized statistics and one-sided reference probabilities for the NANOGrav 15-year data. $p_T$: uniform-phase reference for fixed whitening and weights ($T_{\rm S}$: $p_{\rm agg}$ over $100$ completions). $p_D$: generalized chi-squared null under the Gaussian noise model.}
\label{tab:ng}
\centering
\resizebox{\columnwidth}{!}{%
\begin{tabular}{|c|c|c|c|c|c|}
\hline
Noise model & Statistic & $T$ & $p_T$ & $D$ & $p_D$\\
\hline
ML (refit) & $T_{\rm E}$ & $4.40$ & $6.2\times10^{-4}$ & $5.63$ & $9.4\times10^{-5}$\\
\hline
ML (refit) & $T_{\rm S}$ & $5.87$ & $3.1\times10^{-4}$ & $5.63$ & $9.4\times10^{-5}$\\
\hline
NANOGrav ML & $T_{\rm E}$ & $4.83$ & $3.8\times10^{-4}$ & $5.69$ & $1.1\times10^{-4}$\\
\hline
NANOGrav MAP & $T_{\rm E}$ & $5.47$ & $6.9\times10^{-5}$ & $7.07$ & $5.6\times10^{-6}$\\
\hline
\end{tabular}}
\end{table}

These reference probabilities hold for fixed whitening and weights. Because the noise parameters are estimated from the same data by a time-domain likelihood, the weights are not amplitude measurable in the sense of Proposition~\ref{prop:weights}, and, as recommended in Sec.~\ref{sec:estwhite}, we calibrated the complete procedure by parametric bootstrap. We drew $4000$ Gaussian null data sets from the ML model, independent between pulsars, and for each one re-estimated all $135$ red-noise parameters, rebuilt the coefficients, whitening and weights, and computed $T_{\rm E}$, $T_{\rm S}$ and $D$. The re-estimated $\log_{10}A_{\rm CURN}$ scatters by $0.06$ around its true value. Table~\ref{tab:ngboot} compares the bootstrap exceedance rates with the fixed-model reference thresholds. For $T_{\rm E}$ the rates are consistent with nominal within the resolution of the simulation. A two-sample Kolmogorov-Smirnov test of the bootstrap values against the reference law gives $p=0.30$ ($T_{\rm E}$) and $p=0.58$ ($T_{\rm S}$, one completion), and the standardized $D$ has bootstrap standard deviation $0.954$. Of the $4000$ bootstrap values, $2$ exceed the observed $T_{\rm E}$, a fraction of $5.0\times10^{-4}$ ($95\%$ interval $1.4\times10^{-4}$ to $1.8\times10^{-3}$, consistent with the reference value $6.2\times10^{-4}$), or $(2+1)/(4000+1)=7.5\times10^{-4}$ with the plus-one convention. The aggregated procedure for $T_{\rm S}$, applied to the same data sets with $M=100$ completions each, is conservative, as expected from the factor of two in $p_{\rm agg}$, and none of the $4000$ data sets has $p_{\rm agg}$ below the observed $3.1\times10^{-4}$. A fitted-model parametric bootstrap is not an exact finite-sample test and does not resolve probabilities of order $10^{-4}$; it supports approximate calibration at the levels it resolves.

\begin{table}[t]
\caption{Bootstrap false-alarm rates of the complete procedure, with all noise parameters re-estimated, at the fixed-model reference thresholds ($4000$ simulations, $95\%$ Wilson intervals). $T_{\rm S}$: single completion and aggregated $p_{\rm agg}$ over $100$ completions.}
\label{tab:ngboot}
\centering
\resizebox{\columnwidth}{!}{%
\begin{tabular}{|c|c|c|c|}
\hline
$\alpha$ & $T_{\rm E}$ & $T_{\rm S}$, single & $T_{\rm S}$, $p_{\rm agg}$\\
\hline
$0.1$ & $0.091$ [$0.083$, $0.101$] & $0.097$ [$0.088$, $0.107$] & $0.026$ [$0.022$, $0.031$]\\
\hline
$0.01$ & $0.0095$ [$0.0069$, $0.0130$] & $0.0077$ [$0.0055$, $0.0110$] & $0.0008$ [$0.0003$, $0.0022$]\\
\hline
$0.005$ & $0.0050$ [$0.0032$, $0.0077$] & $0.0045$ [$0.0028$, $0.0071$] & \\
\hline
$0.001$ & $0.0005$ [$0.0001$, $0.0018$] & $0.0005$ [$0.0001$, $0.0018$] & $0$ [$0$, $0.0010$]\\
\hline
\end{tabular}}
\end{table}

The value of a phase statistic depends on how the components are paired, which affects power but not validity: under the null hypothesis the whitened components are independent standard normal variables, so every pairing fixed without looking at the data gives a valid test. We compared four constructions for the ML model: E; (R) random pairings of the retained components; (Q) random orthogonal rotations within clusters of eigenvalues whose consecutive ratios exceed $0.8$, followed by ordered pairing; and S. Over $200$ realizations each, the standardized $T$ has median $4.39$ for R ($5\%$ to $95\%$ range $3.2$ to $5.8$), $4.41$ for Q ($3.8$ to $5.0$) and $5.87$ for S ($4.5$ to $7.4$) (Table~\ref{tab:ngpair} and Fig.~\ref{fig:ngpair}). The frequency-labeled construction is the most sensitive, as expected when the signal is concentrated in individual frequencies, and all constructions give phase coherence well above its reference distribution. Gaussian simulations of an HD background at the CURN amplitude of the ML model (Sec.~\ref{sec:ngpattern}) give standardized single-pattern statistics of $2.2\pm1.7$ for $T_{\rm E}$ and $2.8\pm2.0$ for $D$; the observed ratio $T_{\rm E}/D=0.78$ matches the expected ratio of the means, $0.79$.

\subsection{Dependence on the noise parameters}
\label{sec:ngmargin}

\begin{figure}[t]
\includegraphics[width=\columnwidth]{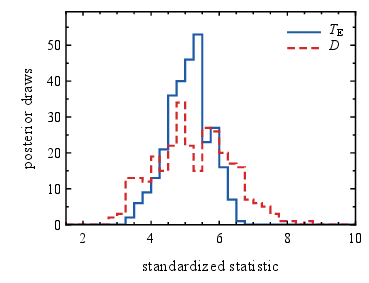}
\caption{Standardized phase statistic $T_{\rm E}$ and cross-correlation statistic $D$ for $300$ draws of the pulsar and common noise parameters from the NANOGrav CURN posterior.}
\label{fig:ngmargin}
\end{figure}

Figure~\ref{fig:ngmargin} shows $T_{\rm E}$ and $D$ for $300$ draws from the NANOGrav CURN posterior. The $68\%$ ranges are $4.48$ to $5.76$ for $T_{\rm E}$ and $4.07$ to $6.39$ for $D$, so the spread of $T_{\rm E}$ is $55\%$ of that of $D$, and the two statistics have correlation $0.47$ over draws. The standardized reference law of $T$ depends on the weights through its higher cumulants and therefore changes with the draw. For $60$ of the $300$ draws we simulated the uniform-phase reference law with that draw's whitening and weights ($3\times10^{5}$ samples each). The reference probabilities of the observed values have median $1.2\times10^{-4}$ and $68\%$ range $4.3\times10^{-5}$ to $4.5\times10^{-4}$; the probability of exceeding $4$ standard deviations varies between draws from $7.7\times10^{-4}$ to $1.6\times10^{-3}$ (median $1.2\times10^{-3}$), and using the reference law of the NANOGrav ML model for all draws would overstate the reference probabilities by a median factor of $1.6$.

\subsection{Calibration under noise-parameter errors}
\label{sec:ngcalib}

\begin{figure*}[t]
\includegraphics[width=0.9\textwidth]{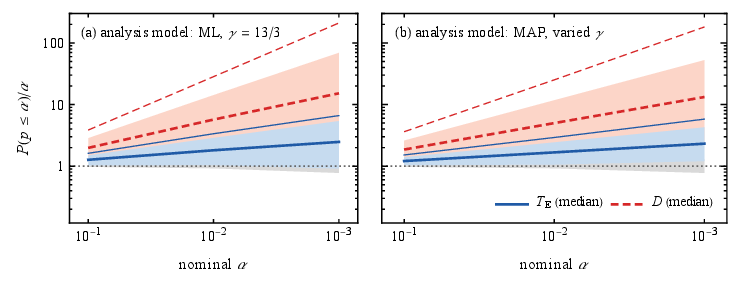}
\caption{Ratio of empirical to nominal false-alarm rate on the NANOGrav 15-year array when null data are generated with noise parameters drawn from the CURN posterior and analyzed with (a) the ML model and (b) the MAP model ($100$ draws, $6\times10^{4}$ data sets each). Thick lines: medians over draws; colored bands: $5\%$ to $95\%$ range over draws; thin lines: largest values; gray band: $95\%$ binomial interval for a calibrated test. Solid: $T_{\rm E}$; dashed: $D$.}
\label{fig:ngcalib}
\end{figure*}

The width of these distributions is not a calibration error. To measure calibration on the real array we repeated the experiment of Sec.~\ref{sec:calib} with the NANOGrav noise posterior in place of synthetic misspecification. For each of $100$ posterior draws, selected from the CURN chain with a fixed random seed that does not depend on the analysis, we generated $6\times10^{4}$ null data sets with the exact covariance of the coefficients of Eq.~\eqref{eq:ngx} under the drawn parameters, mapped them to the whitened coordinates of the analysis model, and analyzed them with the ML or MAP parameters (Fig.~\ref{fig:ngcalib} and Table~\ref{tab:ngcalib}). When analysis and generating parameters coincide, both tests are calibrated. Otherwise, at $\alpha=10^{-3}$ and for the ML model, the false-alarm rate of $D$ is inflated by a median factor of $15$, by more than $51$ in $10\%$ of the draws and by up to $210$, whereas that of $T_{\rm E}$ is inflated by a median factor of $2.5$, by more than $4.9$ in $10\%$ of the draws and by at most $6.6$. For the MAP model the corresponding factors are $13$, $39$ and $182$ for $D$ and $2.3$, $3.9$ and $5.8$ for $T_{\rm E}$. The inflation of $D$ exceeds $10$ in $66\%$ (ML) and $58\%$ (MAP) of the draws and $100$ in $3\%$ of both, and it exceeds that of $T_{\rm E}$ in $100\%$ and $98\%$ of the draws; the draw-by-draw ratio of the two inflation factors has median $6.1$ (ML) and $5.4$ (MAP). The inflation of $T_{\rm E}$ exceeds $5$ in $9\%$ (ML) and $2\%$ (MAP) of the draws and never exceeds $10$. The largest inflation of $D$ occurs for draws with $\log_{10}A_{\rm CURN}=-14.21$, $\gamma=3.44$ (ML) and $-14.13$, $3.29$ (MAP).

These factors quantify the calibration error of the fixed-model tests, not the change in the $p$-value of the observed data set. The residual inflation of $T$ comes from imperfect whitening under the wrong model, which breaks circular symmetry only at second order (Proposition~\ref{prop:noncirc}), whereas the null law of $D$ depends on the model-normalized amplitudes at first order. The real-array result therefore confirms, with noise errors of the size allowed by the NANOGrav posterior, the behavior found for the synthetic array in Sec.~\ref{sec:calib} and for the time-domain test in Sec.~\ref{sec:td}.

\begin{table*}[t]
\caption{False-alarm rates on the NANOGrav 15-year array when null data follow $100$ posterior draws and are analyzed with the ML or MAP model ($6\times10^{4}$ data sets per draw): median, $90$th percentile and largest value over draws, with the $95\%$ Wilson interval of the largest value. With matched parameters all rates agree with nominal.}
\label{tab:ngcalib}
\centering
\begin{tabular}{|c|c|c|c|c|c|c|c|}
\hline
Model & $\alpha$ & $T_{\rm E}$ median & $T_{\rm E}$ $90\%$ & $T_{\rm E}$ largest & $D$ median & $D$ $90\%$ & $D$ largest\\
\hline
ML & $10^{-1}$ & $0.127$ & $0.147$ & $0.162$ [$0.159$, $0.165$] & $0.198$ & $0.261$ & $0.386$ [$0.382$, $0.390$]\\
\hline
ML & $10^{-2}$ & $0.0181$ & $0.0265$ & $0.0336$ [$0.0322$, $0.0351$] & $0.057$ & $0.113$ & $0.284$ [$0.280$, $0.287$]\\
\hline
ML & $10^{-3}$ & $0.0025$ & $0.0049$ & $0.0066$ [$0.0060$, $0.0073$] & $0.015$ & $0.051$ & $0.211$ [$0.207$, $0.214$]\\
\hline
MAP & $10^{-1}$ & $0.121$ & $0.136$ & $0.152$ [$0.149$, $0.155$] & $0.186$ & $0.242$ & $0.362$ [$0.358$, $0.366$]\\
\hline
MAP & $10^{-2}$ & $0.0167$ & $0.0225$ & $0.0292$ [$0.0279$, $0.0306$] & $0.050$ & $0.098$ & $0.252$ [$0.248$, $0.255$]\\
\hline
MAP & $10^{-3}$ & $0.0023$ & $0.0039$ & $0.0058$ [$0.0052$, $0.0064$] & $0.013$ & $0.039$ & $0.182$ [$0.179$, $0.185$]\\
\hline
\end{tabular}
\end{table*}

\subsection{Spatial pattern}
\label{sec:ngpattern}

\begin{figure*}[t]
\includegraphics[width=0.9\textwidth]{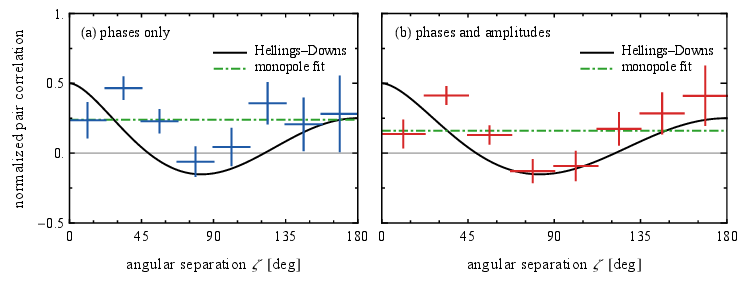}
\caption{Binned pair correlations of the NANOGrav 15-year data versus angular separation, normalized by the fitted HD amplitude, from (a) the phases $\bm s_a$ and (b) the whitened coefficients $\bm y_a$ (ML model, construction E). Solid: HD correlation for distinct pulsars; dash-dotted: best-fit monopole on the same scale. Vertical bars: null standard errors; horizontal bars: bin widths.}
\label{fig:ngorf}
\end{figure*}

We fit HD, monopolar and dipolar patterns jointly to the pair correlations $c_{ab}=\bm s_a^{\top}\bm R_a\bm R_b^{\top}\bm s_b/\|\bm R_a\bm R_b^{\top}\|_F^2$, by weighted least squares with weights $4\|\bm R_a\bm R_b^{\top}\|_F^2$, the inverse null variances of Eq.~\eqref{eq:ngvar} \cite{Sardesai2023}, and do the same with $\bm y_a$ in place of $\bm s_a$ and weights $\|\bm R_a\bm R_b^{\top}\|_F^2$. For the ML model and construction E the joint signal-to-noise ratios are $Z_{\rm HD}=2.19$, $Z_{\rm mono}=3.87$ and $Z_{\rm dip}=0.87$ from phases, and $3.77$, $3.01$ and $0.44$ with amplitudes (Fig.~\ref{fig:ngorf}).

\begin{figure*}[t]
\includegraphics[width=0.9\textwidth]{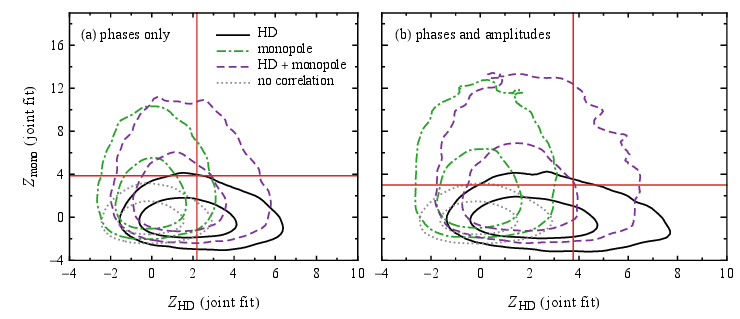}
\caption{$68\%$ and $95\%$ contours of the joint signal-to-noise ratios under the four hypotheses of Table~\ref{tab:ngpat}, from (a) phases and (b) amplitudes. Red lines: observed values.}
\label{fig:ngpat}
\end{figure*}

Because the null laws of these quantities are not normal, we calibrated them with $2\times10^{4}$ Gaussian simulations performed directly in the whitened coordinates of the real array for each of four hypotheses: no correlation; an HD background at the CURN amplitude; a monopolar process with $25\%$ of the CURN power and the rest uncorrelated; and a mixture with $25\%$ monopolar and $75\%$ HD-correlated power. All four keep the marginal covariance of every pulsar, and therefore the whitening, unchanged (Appendix~\ref{app:ngpat}). Table~\ref{tab:ngpat} and Fig.~\ref{fig:ngpat} give the results. Without correlations, values at least as large as observed occur with probabilities $0.024$ ($Z_{\rm HD}$) and $0.0034$ ($Z_{\rm mono}$) for phases, and $0.0014$ and $0.011$ with amplitudes. Under a pure HD background, a phase monopole as large as observed occurs with probability $0.011$, the excess $Z_{\rm mono}-Z_{\rm HD}\geq1.68$ with probability $0.036$, and an amplitude monopole as large as observed with probability $0.031$. A mixture with $25\%$ monopolar and $75\%$ HD-correlated power makes all four observed values typical (probabilities $0.12$ to $0.43$); because the fraction was chosen to reproduce the observed amplitude monopole on average, this agreement is exploratory rather than independent support for an additional process.

\begin{table}[t]
\caption{Probability of joint signal-to-noise ratios at least as large as observed ($2\times10^{4}$ simulations per hypothesis, ML model, construction E). Observed: phases $Z_{\rm HD}=2.19$, $Z_{\rm mono}=3.87$; amplitudes $3.77$, $3.01$.}
\label{tab:ngpat}
\centering
\resizebox{\columnwidth}{!}{%
\begin{tabular}{|c|c|c|c|c|}
\hline
Hypothesis & $Z_{\rm HD}$ phases & $Z_{\rm mono}$ phases & $Z_{\rm HD}$ ampl. & $Z_{\rm mono}$ ampl.\\
\hline
No correlation & $0.024$ & $0.0034$ & $0.0014$ & $0.011$\\
\hline
HD & $0.39$ & $0.011$ & $0.21$ & $0.031$\\
\hline
Monopole (25\%) & $0.032$ & $0.25$ & $0.0034$ & $0.43$\\
\hline
HD (75\%) + monopole (25\%) & $0.28$ & $0.26$ & $0.12$ & $0.43$\\
\hline
\end{tabular}}
\end{table}

\begin{figure*}[t]
\includegraphics[width=0.9\textwidth]{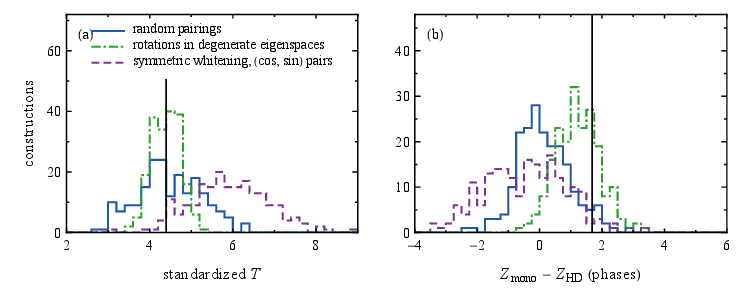}
\caption{(a) Standardized $T$ and (b) phase excess $Z_{\rm mono}-Z_{\rm HD}$ for $200$ realizations of each pairing construction (ML model). Vertical lines: construction E.}
\label{fig:ngpair}
\end{figure*}

The phase monopole, however, is not robust to the pairing construction (Table~\ref{tab:ngpair} and Fig.~\ref{fig:ngpair}). The amplitude-based fits do not depend on the construction, but the phase excess $Z_{\rm mono}-Z_{\rm HD}$ is $1.68$ for construction E and has median $1.21$ over rotations within degenerate eigenspaces ($96\%$ positive), only $0.07$ over random pairings ($52\%$ positive) and $-0.35$ over the frequency-labeled construction S ($38\%$ positive), where the HD component is the larger one ($Z_{\rm HD}=3.74$, $Z_{\rm mono}=3.28$ in median). Phases alone therefore do not separate the HD pattern from a monopole in these data.

\begin{table}[t]
\caption{Standardized single-pattern phase statistic $T$ and joint phase signal-to-noise ratios for four pairing constructions (ML model; medians and $5\%$ to $95\%$ ranges over $200$ realizations).}
\label{tab:ngpair}
\centering
\resizebox{\columnwidth}{!}{%
\begin{tabular}{|c|c|c|c|c|}
\hline
Construction & $T$ & $Z_{\rm HD}$ & $Z_{\rm mono}$ & $Z_{\rm mono}-Z_{\rm HD}>0$\\
\hline
E (eigenvalue order) & $4.40$ & $2.19$ & $3.87$ & yes\\
\hline
R (random pairs) & $4.39$ [$3.17$, $5.77$] & $2.62$ [$1.55$, $3.69$] & $2.75$ [$1.59$, $4.03$] & $52\%$\\
\hline
Q (degenerate rotations) & $4.41$ [$3.83$, $4.95$] & $2.06$ [$1.48$, $2.68$] & $3.25$ [$2.27$, $4.28$] & $96\%$\\
\hline
S (symmetric, completion) & $5.87$ [$4.51$, $7.44$] & $3.74$ [$2.43$, $4.95$] & $3.28$ [$1.58$, $5.01$] & $38\%$\\
\hline
\end{tabular}}
\end{table}

A leave-one-pulsar-out analysis shows that the HD component rests mostly on the same pulsars in the phase and amplitude fits: removing PSRs J2317+1439, J1909$-$3744, J0645+5158 or J0023+0923 lowers the joint $Z_{\rm HD}$ by $1.46$, $1.07$, $0.82$ and $0.74$ with phases and by $1.27$, $1.19$, $0.70$ and $0.59$ with amplitudes. The largest decreases of the phase $Z_{\rm mono}$ come from J0740+6620 ($1.32$) and J0645+5158 ($1.31$). Retaining amplitudes improves the discrimination of HD for these data, but no individual pulsar is responsible for the difference. Under the pure HD background simulated at the fitted CURN amplitude, with this noise model and construction E, the monopolar component is a $1.8\sigma$ to $2.3\sigma$ anomaly, and the construction dependence above makes even this conditional; it does not show that pure HD is disfavored over the whole plausible parameter space, and tail probabilities are not a formal model comparison. A clock-like monopole \cite{Tiburzi2016}, a deficiency of the noise model, or a fluctuation of the background correlations, whose cosmic variance is large at these signal levels \cite{Allen2023,AllenRomano2023}, could produce it. The weight projection of Sec.~\ref{sec:nuis} would make $T$ insensitive to such a monopole to first order, at the cost in efficiency quantified there.

Sky scrambles point the same way. Recomputing $T_{\rm E}$ with the HD weights of $2000$ random isotropic skies gives a distribution with standard deviation $1.24$, wider than the uniform-phase reference law, and $11$ of the $2000$ values exceed the observed $T_{\rm E}$. Scrambling changes the expected pattern while keeping the data, so it tests HD specificity rather than coherence; the excess width reflects correlated phase power that is not specific to HD.

\section{Discussion}
\label{sec:disc}

\subsection{What the result does and does not protect against}

Theorem~\ref{thm:free} protects against noise-model errors that preserve Assumptions 1 and 2 in the description of each pulsar's own noise: wrong spectral shapes, missing red or chromatic processes, non-Gaussian amplitude distributions, outliers and an unknown CURN. It does not protect against processes that are correlated between pulsars, such as clock errors (a monopole) or solar-system ephemeris errors (a dipole), because these violate Assumption 1. In that respect $T$ is no worse than any cross-correlation statistic: it detects correlations, and the question is whether they have the HD shape. Section~\ref{sec:nuis} shows that these processes inflate the false-alarm rate of $T$ by up to a factor of $33$, and that projecting the weights away from monopole and dipole patterns reduces the inflation to a factor of a few at a $13\%$ cost in local efficacy. The projection removes the first-order response only, so a correlated nuisance of large amplitude must still be modeled.

Theorem~\ref{thm:free} also requires invariance under independent rotations of every coefficient, which real data satisfy only after whitening. Whitening is computed from a noise model, so practical calibration is not model independent: Proposition~\ref{prop:noncirc} and Sec.~\ref{sec:td} show that the errors of the whitening model enter at second order, which makes calibration much less sensitive to them than that of $D$, but the time-domain test also shows a residual inflation that grows toward the tail, reaching $1.6$ at $\alpha=10^{-3}$ when the common process is misestimated by a factor of two and a factor of seven when it is ignored. For a claim at the $5\sigma$ level we recommend checking the whitened coefficients of each pulsar for residual non-circularity, for example by estimating $m_{a,k}$ from the posterior predictive distribution of the noise model \cite{Vallisneri2023PPC}, and propagating it through Eq.~\eqref{eq:varnc}. Section~\ref{sec:ng15} carries out this program on the NANOGrav 15-year data: a parametric bootstrap with all noise parameters re-estimated is consistent with nominal calibration at the levels it resolves, and over $100$ posterior draws the false-alarm inflation of $T$ at $\alpha=10^{-3}$ stays below $7$, against up to $210$ for $D$.

\subsection{Relation to other approaches}

Phase shifting \cite{Taylor2017} randomizes the phases of the data to build an empirical null. For $T$ that randomization is not needed: the reference distribution is the uniform-phase law itself, it can be computed once for a given set of weights, and its draws are exactly independent, so the saturation found for quasi-resampling \cite{DiMarco2023} does not arise. Conditioning $D$ on the observed amplitudes and randomizing the phases also gives a valid test, but its reference distribution depends on the data and has no closed-form cumulants. The phase likelihood of Ref.~\cite{Grunthal2026} uses the same information as $T$ and may be more powerful away from the weak-signal limit, at the cost of a learned density estimator. Corollary~\ref{cor:lmp} shows that the two coincide to first order in the signal. The NPMV statistic \cite{vanHaasteren2025NPMV} pursues the opposite trade-off: it recovers power that $D$ leaves unused and remains a quadratic form in model-normalized data, so its null law still depends on the noise model. The approaches are complementary. A detection reported with $D$ or NPMV and confirmed with $T$ would have a significance whose calibration depends on the pulsar noise model only through the whitening, at second order. For the NANOGrav 15-year data the two statistics give $3.7\sigma$ and $3.2\sigma$ to $3.4\sigma$ for the same noise model (Table~\ref{tab:ng}).

\subsection{Cost of robustness and practical use}

In Gaussian noise the loss of efficiency is a factor $\pi^{2}/16$, equivalent to about $13\%$ in weak-signal amplitude. Real pulsar timing noise is not perfectly Gaussian, and Fig.~\ref{fig:are} shows that a modest amount of heavy-tailedness, $\nu\lesssim8$ or a few percent of coefficients with inflated power, removes the loss. The computation is cheap. For 68 pulsars and 14 frequencies, $T$ costs one quadratic form per frequency, the exact cumulants require traces of matrix powers, and $4\times10^{6}$ uniform-phase null draws took about five minutes on two processor cores.

A practical recipe is: (i) fit the timing model and estimate the Fourier coefficients of each pulsar; (ii) whiten each pulsar's quadrature pairs with the inverse symmetric square root of their model covariance, in the rank-aware form of Eq.~\eqref{eq:rankwhite}; (iii) compute the coherence weights from the same model, with any noise parameters estimated from amplitudes only (Proposition~\ref{prop:weights}), and project them away from monopole and dipole patterns if these are a concern, using Eq.~\eqref{eq:proj}; when the noise parameters come from a time-domain fit to irregularly sampled data they are not amplitude measurable, and the fit must be repeated inside the null simulation as described in Sec.~\ref{sec:estwhite}; (iv) evaluate $T$; (v) compute its $p$-value from uniform-phase draws, with the importance sampler for small $p$, and report the GX2 surrogate value as a cross-check; (vi) check the whitened coefficients for residual non-circularity, including the cross-frequency moments of Eq.~\eqref{eq:varnc}, and repeat the calibration with perturbed whitening models, as in Table~\ref{tab:td}.

\section{Conclusions}
\label{sec:concl}

We have constructed a detection statistic for the nanohertz gravitational-wave background whose null distribution is fixed by a symmetry of the data instead of by a noise model. We separate what has been proved, what the simulations support, and what remains to be shown.

\textit{Proved.} If the pulsars are independent and each pulsar's Fourier coefficients are invariant under independent rotations, the null law of $T$ is the uniform-phase law for deterministic weights and for weights estimated from amplitudes. For complex Gaussian local alternatives with known coherence direction, $T$ with HD coherence weights is the locally most powerful phase-based test. Its exact null cumulants up to fourth order are given in closed form, and its local efficacy ratio relative to the cross-correlation statistic is $\pi^{2}/16$ in Gaussian noise, $4$ for Student-$t$ noise with $\nu=3$, and unbounded for contaminated noise; these are local asymptotic efficiencies and do not by themselves rank the tests at finite signal strength. When circular symmetry is replaced by sign symmetry, the null mean stays zero and the variance error is second order in the non-circularity.

\textit{Supported by simulation.} For an array with the NANOGrav 15 yr sky geometry and synthetic noise, the cross-correlation statistic can inflate the false-alarm rate by an order of magnitude in the tail when red noise is left unmodeled, while $T$ stays calibrated. At finite signal amplitudes $D$ is more powerful in Gaussian noise and $T$ in Student-$t$ noise with $\nu=3$, with differences smaller than the local ARE suggests. The null law is strongly non-Gaussian, so significances must be quoted from the exact distribution and not from $T/\sqrt{\kappa_2}$; the $5\sigma$-equivalent threshold of $9.4$ applies to that array and those weights only. The GX2 surrogate was conservative at every threshold we computed for this array. Whitening reduces the gross miscalibration of raw coefficients to a residual error of about $1.6$ at $\alpha=10^{-3}$ for the misspecified models that include the common red process, but not for a white-noise-only model, and weight projection suppresses most of the effect of monopolar and dipolar nuisance correlations, but leaves an inflation of up to a factor of four at $\alpha=10^{-3}$ that grows with the nuisance amplitude.

Rank-aware whitening with independent Gaussian completion yields independent standard-normal quadratures, and hence an exact uniform-phase reference law, when the analyzed coefficient vectors are Gaussian, the null covariance is correctly specified, and the pulsars are independent. With misspecified covariance parameters, a data-dependent whitening estimate, or non-Gaussian time-domain noise, this exact conclusion does not follow; Table~\ref{tab:td} shows false-alarm rates near $0.0016$ at nominal $10^{-3}$ for misspecified common-process models. In these settings the calibration of the phase statistic must be assessed through end-to-end null simulations that repeat the covariance estimation and whitening, including the common-red-process fit.

\textit{Applied to real data.} On the NANOGrav 15-year data, built from the public release, the phase statistic finds HD-weighted inter-pulsar coherence at $3.2\sigma$ to $3.8\sigma$, depending on the noise model and the pairing construction, close to the $3.7\sigma$ to $4.4\sigma$ of the optimal statistic, and a bootstrap that re-estimates all $135$ red-noise parameters supports its approximate calibration. Under noise-parameter errors drawn from the NANOGrav posterior, the false-alarm inflation at $\alpha=10^{-3}$ has median $15$ and reaches $210$ for the optimal statistic, but has median $2.5$ and stays below $7$ for the phase statistic. The phases establish inter-pulsar coherence but do not separate HD from a monopole: the phase monopole seen in one construction is not stable across constructions, and the spatial pattern should be revisited with longer data sets.

\textit{Not yet shown.} We do not have an exact result for whitening with noise parameters estimated from the same irregularly sampled data; for that case we rely on the parametric bootstrap, which does not resolve probabilities of order $10^{-4}$ and below.

Three extensions are natural. The first is the application to the third data release of the International PTA \cite{Mingarelli2026} and to combined data sets \cite{YuAllen2025}, where more pulsars and longer baselines should sharpen the separation of HD from a monopole and the phase statistic can be reported alongside the optimal statistic at negligible cost. The second is a rank-based refinement that reuses some amplitude information, in the spirit of spatial rank tests \cite{Visuri2000}, which could recover part of the Gaussian efficiency while keeping validity. The third is the extension of the cumulant and efficiency analysis to anisotropic backgrounds and non-Einsteinian polarizations, whose overlap reduction functions enter $T$ only through the weights.

\textit{Data availability.} The NANOGrav 15-year data are openly available \cite{NG15zenodo}, and the noise samples are distributed with the NANOGrav background analysis \cite{NG15tutorial}. The analysis code and all derived data underlying the results are provided with this submission and are available from the corresponding authors.

\begin{acknowledgments}
The paper was funded by the National Natural Science Foundation of China 11975145. We thank the NANOGrav Collaboration for making the 15-year data products and noise models public. AI was used for language editing and assistance with numerical implementation and checks. The authors take full responsibility for the scientific content and final manuscript.
\end{acknowledgments}

\appendix

\section{Importance sampling of the null tail}
\label{app:is}

The null distribution of $T$ is that of independent uniform phases, so tail probabilities can be estimated without data. For small $p$ we use a proposal that tilts the phases toward the configuration that maximizes $T$. At frequency $k$ let $\bm v_k$ be the leading eigenvector of $\bm W_k$, with entries of phase $\alpha_{a,k}\in\{0,\pi\}$. We draw a common offset $\theta_{0,k}$ uniformly and then $\phi_{a,k}\sim\mathrm{vM}(\theta_{0,k}+\alpha_{a,k},\kappa_{a,k})$, a von Mises law with concentration $\kappa_{a,k}=c\,|v_{a,k}|\sqrt{N\lambda_{\max,k}/\max_{k'}\lambda_{\max,k'}}$. Integrating over the offset gives the proposal density in closed form,
\begin{equation}
q_k(\bm\phi_k)=\frac{I_0\!\left(\big|\sum_a\kappa_{a,k}e^{i(\phi_{a,k}-\alpha_{a,k})}\big|\right)}{(2\pi)^{N}\prod_aI_0(\kappa_{a,k})},
\end{equation}
where $I_0$ is the modified Bessel function. The importance weight of a draw is $\prod_k(2\pi)^{-N}/q_k(\bm\phi_k)$. For Fig.~\ref{fig:tail} we pool three tilts, $c=0.5$, $0.7$ and $0.9$, with $4\times10^{5}$ draws each.

We validated the sampler on a reduced array of 12 pulsars and 5 frequencies, for which direct Monte Carlo with $4\times10^{7}$ uniform-phase draws reaches the $10^{-7}$ level. The mean importance weight is $0.9999\pm0.0008$, and the two estimates of $P_0(T/\sqrt{\kappa_2}>t)$ agree within one combined standard error at every threshold from $t=2$ to $t=6.5$, where both give $2.6\times10^{-7}$. For the full 68-pulsar array the estimates agree with direct Monte Carlo for $3\leq t\leq7$; beyond $t=7$ the direct estimate rests on fewer than ten events and is dominated by a few rare configurations.

To assess the stability of the tail estimate at the $5\sigma$-equivalent level we compared five proposals, each run with five independent seeds of $2\times10^{5}$ draws: the eigenvector-tilted proposal with $c=0.5$, $0.7$ and $0.9$, and a proposal with the same concentration for every pulsar ($c=0.9$ and $1.2$). Table~\ref{tab:is} lists, for $P_0(T/\sqrt{\kappa_2}>9.4)$, the mean and standard deviation of the estimate over seeds, the range of the effective sample size of the exceeding draws, $(\sum_iw_i\mathbb{1}_i)^{2}/\sum_iw_i^{2}\mathbb{1}_i$, and the range of the mean weight, which should be close to one. The eigenvector proposal with $c=0.7$ is clearly the best: its estimates vary by $4\%$ between seeds and its effective sample size is $200$ to $440$. Stronger tilts and uniform concentrations produce weight degeneracy, visible as mean weights far from one and effective sample sizes below ten, and their individual estimates scatter by $30$ to $45\%$, although their averages are compatible. With the $c=0.7$ proposal and ten further independent runs, we find $P_0(T/\sqrt{\kappa_2}>9.4)=(2.79\pm0.15)\times10^{-7}$ and a $5\sigma$-equivalent threshold of $9.38\pm0.03$, where the single-run scatter of the threshold is $0.08$. We quote $9.4$ in the text. Each run consists of $2\times10^{5}$ draws, and its estimate is the plain importance-sampling average $\frac1M\sum_iw_i\mathbb{1}\{T_i>t\}$ with the exact density ratio $w_i$, which is unbiased; we do not self-normalize by $\sum_iw_i$. The quoted value is the unweighted mean of the ten run estimates and the quoted uncertainty is the standard error of that mean, that is, the standard deviation over runs divided by $\sqrt{10}$; the standard deviation over runs is $17\%$ of the mean at $t=9.4$. The threshold is obtained for each run by log-linear interpolation of its estimated survival function, and $9.38\pm0.03$ is the mean and standard error over runs. For Fig.~\ref{fig:tail}, where proposals with $c=0.5$, $0.7$ and $0.9$ are combined, each batch of $5\times10^{4}$ draws gives an unbiased estimate under its own proposal density, and the curve is the unweighted average of the batch estimates; because every batch has the same size, this is equivalent to giving each proposal equal weight. Table~\ref{tab:is} shows that the $c=0.9$ batches have the largest variance, so the single-proposal $c=0.7$ result above is the one we recommend.

\begin{table}
\caption{Importance-sampling diagnostics at $T/\sqrt{\kappa_2}=9.4$ for the 68-pulsar array, five independent seeds of $2\times10^{5}$ draws per proposal. ESS is the effective sample size of the exceeding draws.}
\label{tab:is}
\centering
\resizebox{\columnwidth}{!}{%
\begin{tabular}{|c|c|c|c|c|}
\hline
Proposal & Mean & Seed s.d. & ESS & Mean weight\\
\hline
Eigenvector, $c=0.5$ & $2.85\times10^{-7}$ & $17\%$ & 28 to 152 & 0.99 to 1.00\\
\hline
Eigenvector, $c=0.7$ & $2.63\times10^{-7}$ & $4\%$ & 209 to 437 & 0.96 to 1.06\\
\hline
Eigenvector, $c=0.9$ & $3.31\times10^{-7}$ & $33\%$ & 3 to 373 & 0.65 to 0.97\\
\hline
Uniform, $c=0.9$ & $3.13\times10^{-7}$ & $34\%$ & 5 to 17 & 0.58 to 1.98\\
\hline
Uniform, $c=1.2$ & $1.74\times10^{-7}$ & $44\%$ & 3 to 49 & 0.04 to 0.12\\
\hline
\end{tabular}}
\end{table}

\section{Local expansion of the spatial sign}
\label{app:sign}

Let $n$ be circularly symmetric with a bounded density on $\mathbb{C}$ and $\E|n|^{2}<\infty$, and let $h$ be independent of $n$. Write $n=re^{i\theta}$ with $\theta$ uniform and independent of $r$. For fixed $r$ and $h$ define the circle average $m_r(h)=(2\pi)^{-1}\int_0^{2\pi}(re^{i\theta}+h)/|re^{i\theta}+h|\,d\theta$, so that $\E[s\,|\,h]=\E_r[m_r(h)]$. The map $u\mapsto u/|u|$ has derivative $(h-\re(h\bar u)u/|u|^{2})/|u|$ in the direction $h$, whose circle average at $|u|=r$ is $h/(2r)$. The substitution $\theta\to\theta+\pi$ shows that $m_r(-h)=-m_r(h)$, so the expansion of $m_r$ contains only odd powers of $h$, and for $|h|<r$
\begin{equation}
m_r(h)=\frac{h}{2r}+O\!\left(\frac{|h|^{3}}{r^{3}}\right).
\end{equation}
For $r\leq|h|$ we use only $|m_r(h)|\leq1$. Hence
\begin{align}
\Big|\E[s\,|\,h]-\tfrac12\E\big[|n|^{-1}\big]h\Big|\leq{}&C|h|^{3}\,\E\big[|n|^{-3};|n|>|h|\big]\nonumber\\
&+\tfrac{|h|}{2}\E\big[|n|^{-1};|n|\leq|h|\big]+P(|n|\leq|h|).
\end{align}
A bounded density gives $P(|n|\leq\delta)=O(\delta^{2})$, $\E[|n|^{-1};|n|\leq\delta]=O(\delta)$ and $\E[|n|^{-3};|n|>\delta]=O(\delta^{-1})$ as $\delta\to0$, so every term on the right is $O(|h|^{2})$. Write $\E[s\,|\,h]=\frac12\E[|n|^{-1}]\,h+R(h)$. Since the law of $n$ is invariant under rotations, $R(e^{i\theta}h)=e^{i\theta}R(h)$, so $R(h)=h\,g(|h|)$ for a scalar function with $|g(r)|\leq Cr$.

The pair response follows by averaging over the signal. Let $(h_a,h_b)$ be the complex Gaussian signal components of two pulsars, with $\E|h_a|^{2}=\varepsilon\sigma_a^{2}$, $\E|h_b|^{2}=\varepsilon\sigma_b^{2}$ and $\E h_ah_b^{*}=\varepsilon\gamma$, and let the noises be independent of each other and of the signal. Then
\begin{align}
\E[s_as_b^{*}]={}&\tfrac14\E|n_a|^{-1}\E|n_b|^{-1}\,\varepsilon\gamma
+\tfrac12\E|n_a|^{-1}\,\E[h_aR(h_b)^{*}]\nonumber\\
&+\tfrac12\E|n_b|^{-1}\,\E[R(h_a)h_b^{*}]+\E[R(h_a)R(h_b)^{*}].
\end{align}
The first term is the leading term of Eq.~\eqref{eq:pairresp}. For the second, $\E[h_a\,|\,h_b]=(\gamma/\sigma_b^{2})\,h_b$ for jointly Gaussian circular variables, so $\E[h_aR(h_b)^{*}]=(\gamma/\sigma_b^{2})\E[|h_b|^{2}g(|h_b|)]$, whose modulus is at most $C|\gamma|\sigma_b^{-2}\E|h_b|^{3}=O(\varepsilon^{3/2})$; the third term is bounded in the same way. The last term is at most $C^{2}\E[|h_a|^{2}|h_b|^{2}]=O(\varepsilon^{2})$. Hence the remainder in Eq.~\eqref{eq:pairresp} is $O(\varepsilon^{3/2})$, which is $o(\varepsilon)$. The rotation and odd symmetries remove the terms of even order in $h$ but do not by themselves give $O(\varepsilon^{2})$, because the general bound $|g(r)|\leq Cr$ comes from the region $|n|<|h|$, which depends on the behaviour of the noise density near zero. For Gaussian noise the circle average is an analytic odd function of $h$, so $|g(r)|\leq Cr^{2}$, the cross terms are $O(\varepsilon^{2})$, and the remainder is $O(\varepsilon^{2})$; this is also visible in the exact pair moment of Eq.~\eqref{eq:pair}. The heavy tails of the Student-$t$ and contaminated laws enter only through $\E|n|^{2}$ in the normalization of $D$, which is finite for $\nu>2$. The Gaussian, Student-$t$ and contaminated Gaussian laws all have bounded densities, so they satisfy the conditions.

The constant in the bound on $R$ depends on the noise law only through an upper bound on its density, after scaling to unit variance, and on $\E|n|^{-1}$; it does not depend on any other feature of the law. For a family of noise laws, one for each pulsar and frequency, the remainder is therefore uniform whenever the scaled densities are uniformly bounded. This holds automatically for the finitely many pulsars and frequencies of a given array, so the sum over $k$ and $a<b$ in $\E_\varepsilon T$ has a remainder of order $\varepsilon^{3/2}MK$ (order $\varepsilon^{2}MK$ for Gaussian noise) with $M=N(N-1)/2$, while the leading term is of order $\varepsilon\sum\rho^{2}\xi_a\xi_b$. The local expansion is thus accurate when $\varepsilon$ is small compared with the typical coherence response per pair, which is the weak-signal regime of Ref.~\cite{Siemens2013}. For a sequence of arrays with growing $N$ and $K$, as in the Pitman limit, the uniform density bound must be assumed; it excludes, for example, noise laws with a point mass or an increasingly concentrated component near zero amplitude.

Two kinds of uniformity should be kept apart: uniform control of each pairwise remainder, and control of the remainder of the whole statistic, which also depends on the weights and on how the array grows. Index the pair-frequency terms by $i=(a,b,k)$, and suppose the pairwise bound $|\E_\varepsilon\cos(\phi_{a,k}-\phi_{b,k})-\varepsilon\rho_i\xi_{a,k}\xi_{b,k}|\leq C\varepsilon^{3/2}$ holds with the same $C$ for all $i$ and all arrays in the sequence. With
\begin{equation}
S_n=\sum_iw_i\rho_i\xi_{a,k}\xi_{b,k},\qquad L_n=\sum_i|w_i|,
\end{equation}
the mean of the statistic satisfies $|\E_\varepsilon T-\varepsilon S_n|\leq C\varepsilon^{3/2}L_n$. Two different sufficient conditions follow along a sequence $\varepsilon=\varepsilon_n\to0$. Relative control of the mean expansion, which is what the Pitman efficacy uses, holds if $S_n\neq0$ and
\begin{equation}
\varepsilon_n^{1/2}L_n/|S_n|\to0 .
\label{eq:R1}
\end{equation}
Vanishing of the standardized remainder holds if
\begin{equation}
\varepsilon_n^{3/2}L_n/\sqrt{\kappa_{2,n}}\to0 .
\label{eq:R2}
\end{equation}
These are not equivalent: Eq.~\eqref{eq:R1} controls the remainder relative to the leading mean, and Eq.~\eqref{eq:R2} controls it in units of the null standard deviation. Our efficiency argument requires Eq.~\eqref{eq:R1}. The HD coherences and general weights can have either sign, so $S_n$ can be reduced by cancellation; for matched weights $w_i=\rho_i$ with positive radial factors, however, $S_n=\sum_i\rho_i^{2}\xi_{a,k}\xi_{b,k}>0$, no cancellation occurs, and Eq.~\eqref{eq:R1} becomes $\varepsilon_n^{1/2}\sum_i|\rho_i|/\sum_i\rho_i^{2}\xi_{a,k}\xi_{b,k}\to0$. As an illustration only, if the $J=MK$ terms have comparable magnitudes $|\rho_i|\asymp\bar\rho$ and $\xi$-products of order one, then $L_n\asymp J\bar\rho$ and $S_n\asymp J\bar\rho^{2}$, and with the Pitman scaling $\varepsilon_n\asymp(J\bar\rho^{2})^{-1/2}$ the condition reduces to $J^{-1/4}\bar\rho^{-3/2}\to0$, that is $\bar\rho\gg J^{-1/6}$. In a heterogeneous array the actual sums, including the radial factors, should be used in Eq.~\eqref{eq:R1} instead of a typical coherence. The ARE values of Sec.~\ref{sec:eff} should be read with this condition attached.

\section{Data preparation, noise-model fit and numerical implementation for the NANOGrav data}
\label{app:ngnum}

\textit{Data.} For each pulsar we read the narrowband timing model and arrival times of release 2.0.0 \cite{NG15zenodo} with PINT \cite{PINT}, using the DE440 ephemeris, the TT(BIPM2019) time scale and the clock files of the release. We take the residuals, the timing-model design matrix, the barycentric arrival times, the uncertainties scaled by the EFAC and EQUAD values of the timing model, and its ECORR values, with one-day epochs. Pulsars that also have single-telescope files are used in their combined form. The timing model of PSR J1024$-$0719 lists a third spin-frequency derivative of value zero as a free parameter; we leave this column out, as in the analysis files distributed with the NANOGrav background analysis \cite{NG15tutorial}. Compared with those files, the arrival times, uncertainties and white-noise parameters agree exactly, the timing-model column spaces coincide, and the residuals agree to $10^{-4}$ of their rms in the median. The sky positions of PSRs B1855+09, B1937+21 and B1953+29 in those files differ by $0.46^{\circ}$ to $0.59^{\circ}$ from the coordinates of the release timing models, which we use. The resulting Fourier statistics differ from those of the analysis files by a median relative amount of $10^{-5}$ in $\bm Q_a$ and $1.5\times10^{-3}$ in $\bm q_a$ (largest $9\times10^{-3}$), and the statistics of Table~\ref{tab:ng} change by less than $1\%$.

\textit{Noise-model fit.} With the white-noise parameters fixed at the NANOGrav values and the timing model marginalized, the likelihood of the red-noise parameters depends on the data only through $\bm q_a=\bm F_{30}^{\top}\bm P_a\bm r_a$ and $\bm Q_a=\bm F_{30}^{\top}\bm P_a\bm F_{30}$, where $\bm F_{30}$ is the $30$-frequency red-noise basis and $\bm P_a$ the timing-model-marginalized white-noise precision:
\begin{align}
-2\ln L=&\sum_a\Big[\ln\det\bm\Phi_a+\ln\det(\bm\Phi_a^{-1}+\bm Q_a)\nonumber\\
&-\bm q_a^{\top}(\bm\Phi_a^{-1}+\bm Q_a)^{-1}\bm q_a\Big]+\text{const},
\end{align}
with $\bm\Phi_a$ the diagonal power-law prior of the intrinsic red noise ($30$ frequencies) plus the CURN ($14$ frequencies, $\gamma=13/3$). We maximize over the $134$ intrinsic parameters ($\log_{10}A\in[-20,-11]$, $\gamma\in[0,7]$, the NANOGrav prior ranges) and the CURN amplitude by alternating per-pulsar and common updates. The fit gives $\log_{10}A_{\rm CURN}=-14.77$ against $-14.67$ for the NANOGrav ML sample, improves $\ln L$ by $24$, and changes the intrinsic parameters by a median of $0.09$ in $\log_{10}A$ and $0.21$ in $\gamma$. The same fit, applied to each simulated data set, is the re-estimation step of the bootstrap of Sec.~\ref{sec:ngsig}.

\textit{Numerical implementation.} The small eigenvalues of the coefficient covariance are close to the limit of double precision, because the timing model makes low-frequency sinusoids nearly degenerate over short baselines (Sec.~\ref{sec:noncirc}). Forming $\bm Q_a$ and $\bm Q_a-\bm Q_a(\bm\Phi_a^{-1}+\bm Q_a)^{-1}\bm Q_a$ by subtraction loses this precision. We therefore whiten the residuals and basis exactly with block Cholesky factors of the white-noise covariance (diagonal plus ECORR blocks), remove the timing model with a QR factorization, and take the thin singular value decomposition $\tilde{\bm F}_a=\bm U_a\bm S_a\bm V_a^{\top}$ of the projected basis. With $\bm B_a=\bm V_a\bm S_a$, $\bm c_a=\bm U_a^{\top}\tilde{\bm r}_a$ and $\bm G_a=\bm I+\bm B_a^{\top}\bm\Phi_a\bm B_a$,
\begin{align}
\bm F_{30}^{\top}\bm\Sigma_a^{-1}\bm F_{30}&=\bm B_a\bm G_a^{-1}\bm B_a^{\top},\nonumber\\
\bm F_{30}^{\top}\bm\Sigma_a^{-1}\bm r_a&=\bm B_a\bm G_a^{-1}\bm c_a,\nonumber\\
-2\ln L&=\sum_a\big[\ln\det\bm G_a+\bm c_a^{\top}\bm G_a^{-1}\bm c_a\big]+\text{const},
\end{align}
and $\bm c_a\sim\mathcal N(\bm0,\bm G_a)$ under the model, with $\bm G_a\geq\bm I$. The coefficients and covariance of Eq.~\eqref{eq:ngx} are the rows and columns of these quantities that belong to the $14$ background frequencies. No subtraction of large terms occurs, all matrices are symmetric by construction, and the eigenbasis whitening reproduces the identity to $2.4\times10^{-5}$ (median $4\times10^{-8}$) in the retained directions. An implementation that formed these matrices by subtraction retained $1406$ dimensions, some of them dominated by rounding error; the present one retains $1288$. All simulations draw $\bm c_a$ from $\mathcal N(\bm0,\bm G_a)$ by Cholesky factorization, without clipping.

\section{Construction S}
\label{app:ngS}

Let $\bm V_{r,a},\bm\Lambda_{r,a}$ hold the $r_a$ eigenpairs of $\bm C_a$ with $\lambda>10^{-12}\lambda_{\max}$ and $\bm V_{\perp,a}$ the others, and set, as in Eq.~\eqref{eq:rankwhite},
\begin{equation}
\bm H_a=\bm V_{r,a}\bm\Lambda_{r,a}^{-1/2}\bm V_{r,a}^{\top},\qquad \bm y^{\rm S}_a=\bm H_a\bm x_a+\bm V_{\perp,a}\bm\zeta_a,
\end{equation}
with $\bm\zeta_a\sim\mathcal N(\bm0,\bm I)$ independent of the data and of the other pulsars. Under the correctly specified Gaussian null, $\bm y^{\rm S}_a\sim\mathcal N(\bm0,\bm I_{2K})$ in all $28$ dimensions, so no parity condition arises. The response matrix is $\bm A_a=\bm H_a\bm C_a\bm\Phi^{1/2}$ and, for $a\neq b$, $\mathrm{Cov}(\bm y^{\rm S}_a,\bm y^{\rm S}_b)=\Gamma_{ab}\bm A_a\bm A_b^{\top}$. The pairs are $(y^{\rm S}_{a,\cos k},y^{\rm S}_{a,\sin k})$, $\bm s^{\rm S}_a$ is $\bm y^{\rm S}_a$ with each pair scaled to unit length, and
\begin{align}
T_{\rm S}&=\frac12\sum_{a\neq b}\Gamma_{ab}(\bm A_a^{\top}\bm s^{\rm S}_a)\cdot(\bm A_b^{\top}\bm s^{\rm S}_b),\nonumber\\
\Var_0T_{\rm S}&=\frac14\sum_{a<b}\Gamma_{ab}^2\|\bm A_a\bm A_b^{\top}\|_F^2 .
\end{align}
For $M$ independent completions $\bm\zeta^{(m)}$ with single-completion $p$-values $p_m$, the aggregated value $p_{\rm agg}=\min\{1,(2/M)\sum_m p_m\}$ is valid under arbitrary dependence among the $p_m$ provided each $p_m$ is valid \cite{VovkWang2020}. When the whitening is estimated from the same data this condition is not guaranteed, which is why the aggregated procedure is calibrated directly by the bootstrap of Sec.~\ref{sec:ngsig}.

\section{Simulation of spatial patterns on the real array}
\label{app:ngpat}

Under a correlated background the pair correlations $c_{ab}$ of Sec.~\ref{sec:ngpattern} are no longer uncorrelated, so the joint signal-to-noise ratios were calibrated with Gaussian simulations performed directly in the whitened coordinates of the real array, $\bm y_a=\bm R_a\bm g_a+\bm E_a\bm\xi_a$ with $\bm E_a\bm E_a^{\top}=\bm I-\bm R_a\bm R_a^{\top}$. All four hypotheses keep the marginal covariance of every pulsar, and therefore the whitening model, unchanged: with $\bm\Gamma_{\rm HD}$ the HD matrix (unit diagonal) and $\bm J$ the all-ones matrix, the effective spatial correlation of the common process is $\bm I$ (no correlation), $\bm\Gamma_{\rm HD}$ (HD), $(1-f)\bm I+f\bm J$ (monopole) and $(1-f)\bm\Gamma_{\rm HD}+f\bm J$ (mixture), all with unit diagonal, so the monopole replaces rather than adds common power. This is implemented as $\bm g_a=\sqrt{1-f}\,\bm g^{(0)}_a+\sqrt f\,\bm m$ with $\bm m$ shared by all pulsars and $\bm g^{(0)}$ uncorrelated or HD correlated, and $f=0.25$. With $\bm L_a=\bm\Lambda_{r,a}^{-1/2}\bm V_{r,a}^{\top}$ the residual covariance after projection and whitening is
\begin{equation}
\bm L_a(\bm C_a-\bm C_a\bm\Phi\bm C_a)\bm L_a^{\top}=\bm I_{r_a}-\bm R_a\bm R_a^{\top},
\end{equation}
and the largest singular value of $\bm R_a$ over all pulsars is $0.9993$, so its smallest eigenvalue is at least $1-0.9993^2\simeq1.4\times10^{-3}$ and $\bm E_a$ is a Cholesky factor; no clipping is involved. The tail probabilities in Table~\ref{tab:ngpat} are conditional on the simulated amplitude, the noise model and the construction, and are not a formal model comparison.

\section{Reproducibility}

All results were obtained using Python scripts with NumPy and SciPy, with PINT for the preparation of the NANOGrav data, and independently verified with Mathematica. The synthetic array, the noise draws and the analysis use fixed random seeds. The scripts, which contain the uniform-phase null simulation, the importance sampler, the synthetic array configuration, the NANOGrav data preparation and analysis, and the code that reproduces every figure and table, are provided as supplementary material and will be deposited in a public repository with a persistent identifier on publication. The supplementary archive submitted with this manuscript contains every script with its fixed random seed, a list of which script produces each figure and table, and the diagnostic scripts for the cross-frequency moments of Sec.~\ref{sec:td}, so that referees can run them directly.

\end{document}